\documentclass[aps,showpacs,prd,twocolumn,nofootinbib,nobibnotes,]{revtex4-2}

\usepackage{bbold}
\usepackage{color}
\usepackage{latexsym}
\usepackage{amsmath}
\usepackage{amssymb}
\usepackage[utf8]{inputenc}
\usepackage{amsmath}
\usepackage{amsfonts}
\usepackage{bm}
\usepackage{bbold}
\usepackage{braket}
\usepackage{amssymb}
\usepackage{epstopdf}
\usepackage{epsfig}
\usepackage{eufrak}
\usepackage{euscript}
\usepackage{pstricks}
\usepackage{graphics}
\usepackage{graphicx}
\usepackage{float}	
\usepackage{picture}
\usepackage{appendix}
\usepackage{enumitem}
\usepackage{dsfont}
\usepackage{dsfont}
\usepackage{upgreek}
\usepackage{units}
\usepackage{enumitem}
\usepackage{placeins}
\usepackage{array}[=2016-10-06]
\usepackage{ulem}
\usepackage{accents}
\usepackage{orcidlink}
\usepackage{comment} 

\usepackage{hyperref}
\hypersetup{
    colorlinks=true,
    linkcolor=blue,
    filecolor=red,
    urlcolor=blue,
    citecolor=blue
}
\newcolumntype{C}[1]{>{\centering\arraybackslash}m{#1}}
\renewcommand{\eqref}[1]{\mbox{Eq.~(\ref{#1})}}

\definecolor{ForestGreen}{rgb}{0.13,0.55,0.13}

\usepackage{fixmath}

\usepackage{booktabs}

\begin{document}
\title{Optical signatures of a cold rotating chiral plasma}
\author{Filipe S. Ribeiro\orcidlink{0000-0003-4142-4304}$^{a,d}$}
\email{filipe.ribeiro@ufma.br, filipe99ribeiro@hotmail.com}

\author{João Paulo S. Melo\orcidlink{0000-0001-6215-8186}$^{b}$}
\email{jpsm@cbpf.br, joaopaulo\_15@hotmail.com}

\author{Pedro D. S. Silva\orcidlink{0000-0001-5213-5183}$^{c}$}
\email{pedro.dss@ufma.br, pdiego.10@hotmail.com}

\author{Manoel M. Ferreira Jr.\orcidlink{0000-0002-4691-8090}$^{a,d}$}
\email{manojr.ufma@gmail.com, manoel.messias@ufma.br}

\affiliation{$^a$Programa de P\'{o}s-graduaç\~{a}o em F\'{i}sica, Universidade Federal do Maranh\~{a}o, Campus	Universit\'{a}rio do Bacanga, S\~{a}o Lu\'is, {Maranhão} 65080-805, Brazil}
\affiliation{$^b$Centro Brasileiro de Pesquisas Físicas, R. Dr. Xavier Sigaud 150, Botafogo, Rio de Janeiro, Rio de Janeiro 22290-180,  Brazil}
\affiliation{$^c$Coordena\c{c}\~ao do Curso de Ci\^encias Naturais - F\'isica, Universidade Federal do Maranh\~ao, Campus de Bacabal, Bacabal, Maranh\~ao, 65700-000, Brazil}
\affiliation{$^d$Coordenação do Curso de Física Bacharelado, Universidade Federal do Maranh\~{a}o, Campus Universit\'{a}rio do Bacanga, S\~{a}o Lu\'is, Maranh\~ao 65080-805, Brazil}

\begin{abstract}

In this work, we investigate electromagnetic properties of rotating chiral plasmas, focusing on propagating modes and optical effects (birefringence, Faraday rotation and dichroism). First, we briefly discuss some aspects of a cold rotating plasma and how the angular velocity introduces anisotropic contributions to the plasma constitutive relations, leading to a mechanical-optical rotation (MOR) contribution to the polarization rotation of the plasma.  We then consider the Maxwell-Carroll-Field-Jackiw (MCFJ) framework to describe a rotating plasma endowed with chiral magnetic current, and derive the refractive indices and associated circularly polarized modes. The frequency regions where absorption occurs are also modified, with absorption being mitigated or suppressed in the low-frequency regime. The chiral factor modifies the rotatory power inversion frequency associated with the mechanical rotation of the plasma. Moreover, an additional reversal frequency arises in the high-frequency regime due to the chiral contribution. These findings provide optical signatures that may be useful for identifying the presence of chiral currents in rotating magnetized~plasmas.

\end{abstract}
%
%\pacs{11.30.Cp, 41.20.Jb, 41.90.+e, 42.25.Lc}
%
\maketitle
\newpage
\pagestyle{myheadings}
\section{Introduction}

The propagation of electromagnetic waves through matter provides a powerful tool to probe the physical properties of the medium and fundamental phenomena governing wave propagation and wave-matter interactions \cite{refZANGWILL, refJACKSON}.  In particular, magnetized plasmas constitute one of the most important examples of naturally birefringent media, whose electromagnetic properties have been extensively discussed in standard plasma physics textbooks \cite{Stix,STURROK,Boyd,Bittencourt,Gurnett,Piel,Chabert11}. The presence of an external magnetic field breaks the degeneracy between right- and left-handed circularly polarized waves, leading to different phase velocities for the two modes. As a consequence, the polarization plane of a linearly polarized wave rotates as it travels through the plasma, giving rise to the well-known Faraday rotation \cite{refHartree,Porter}. This phenomenon has found applications in a variety of scenarios, including the Earth's ionosphere \cite{Appleton32,RATCLIFF2}, nonlinear electrodynamics \cite{Helayel}, axion-plasmon polaritons \cite{Terças18}, and condensed matter systems \cite{Chang1, Qiu, Zou}.

Another important source of optical activity, beyond magnetically induced effects, is the motion of the medium and its influence on electromagnetic wave propagation. Early investigations of this problem date back to Fermi, who first considered light propagation in rotating dielectric media \cite{Fermi23}. It is known that a moving dielectric can mimic an effective gravitational field for light \cite{Leonhardt1}, making it possible to create dielectric analogs of gravitational effects that are usually associated with astrophysical systems \cite{Leonhardt2}. Uniform motion of a medium parallel to the interface at which refraction occurs was investigated as another origin for negative refraction \cite{Kong1,Mackay}, whereas a dielectric moving at relativistic velocities was shown to support modified propagating modes that give rise to birefringence \cite{Fumeron}.

The problem of a rotating medium was addressed within the framework of relativistic electrodynamics, showing that the mechanical rotation of the medium removes the degeneracy between right- and left-handed circularly polarized waves, yielding an additional rotation of the polarization plane, known as mechanical-optical rotation (MOR), whose magnitude depends on both the phase and group refractive indices \cite{Player76}. For a wave vector having a component perpendicular to the medium motion, the transverse Fresnel drag can determine the deviation of the beam \cite{Carusotto}, causing the known image rotation effect \cite{Padgett}. A complementary perspective revealed that MOR can be interpreted as arising from the interaction between the medium rotation and the orbital angular momentum carried by light \cite{Gotte07}.

More recently, the MOR theory was extended to magnetized plasmas \cite{Gueroult23}, showing that the medium rotation modifies the plasma dielectric tensor and provides an additional contribution to polarization rotation beyond the conventional Faraday effect. Moreover, it was shown that the refraction of a wave at the interface of a moving magnetized plasma changes the direction of the wave vector and the group velocity, causing a pronounced asymmetric transverse drift that mainly affects the low-frequency extraordinary mode (X-mode) \cite{Langlois25}. Besides the image rotation effect in dielectric media, this effect also appears in rotating plasmas through the interaction of the orbital angular momentum of structured beams and the angular momentum of the medium \cite{Gueroult25}. The resulting image rotation was experimentally observed for the first time in a laboratory through the propagation of Alfv\'en waves in a plasma with controlled rotation, directly validating the fundamental theories of electromagnetic drag in complex astrophysical and laboratory media \cite{Gueroult25}.

Furthermore, when the plasma undergoes rigid-body rotation along the magnetic field, a new cutoff frequency emerges in the sub-GHz range. Above this threshold, the mechanical-optical polarization drag adds to the conventional Faraday effect, and it can be strongly enhanced, by up to four orders of magnitude near GHz frequencies, due to the sharp increase in the effective group index of the medium \cite{Gueroult}. These effects also occur in the magnetosphere of rotating neutron stars, where the MOR contribution is indistinguishable from Faraday rotation in the GHz band, but can be identified near a characteristic cutoff frequency in the sub-GHz range. In this regime, the polarization rotation deviates from the usual $\lambda^2$ dependence, resulting in a wavelength-dependent rotation measure.  This provides a distinct observational signature for determining the direction of pulsar rotation \cite{Gueroult19}.

In this work, we extend the rotating plasma framework by incorporating effects associated with the chiral magnetic effect (CME) \cite{Fukushima}, for which the current density is given by \cite{Qiu, Kharzeev1} $ \bm J_{\textrm{\tiny CME}} = \frac{e^2}{4\pi^2} (\Delta\mu) \bm  B $, where $e$ is the elementary charge, $\bm{B}$ is the applied magnetic field, and $\Delta\mu \equiv \mu_R - \mu_L$ is the chiral chemical potential, a quantity that expresses the asymmetry between the density of right- and left-handed chiral fermions in the system, as pointed out in  \cite{Kharzeev1}. This quantum-induced effect has been the subject of studies in quark-gluon chiral magnetized plasma \cite{Fukushima08, Inghirami20}. The CME has also been studied in astrophysics as a possible way to explain intense magnetic fields of neutron stars (of the order of $10^{15}$~G) \cite{Dvornikov15, Dvornikov17, Leite}. In condensed matter systems, the CME  also plays an important role, with experimental evidence reported in \cite{LiKharzeev}. Various other investigations addressing different aspects of the CME can be found in the literature,  including connections with matter subject to electroweak interaction \cite{Maxim1, Dvornikov,  Dvornikov18a, Dvornikov18b},  anomalous transport in Weyl semimetals \cite{Landsteiner}, and chiral superconductivity \cite{Kharzeev17}.

The CME can be incorporated into Maxwell's equations by means of the axion-like coupling,
$\mathcal{L}_{\rm int} \sim \theta F_{\mu\nu}\tilde{F}^{\mu\nu}$,  where $\theta$ is a pseudoscalar denoting the axion field\footnote{Here, $F^{\mu\nu}=\partial^\mu A^\nu-\partial^\nu A^\mu$ is the electromagnetic field strength tensor, with $A^\mu=\left(\phi/c,\bm{A}\right)$ being the electromagnetic four-potential, whose temporal and spatial components represent the scalar and vector potentials, respectively. The dual field strength tensor is defined as 
$\tilde{F}^{\mu\nu}=\frac{1}{2}\epsilon^{\mu\nu\alpha\beta}F_{\alpha\beta}$.}.
In this framework, Maxwell's equations acquire additional terms proportional to the spatial and temporal derivatives of the axion field $\theta$ \cite{Wilczek, Sikivie, Sekine, Paixao}. Among these contributions, the term $(\partial_t\theta)\bm{B}$  can be phenomenologically interpreted as the chiral magnetic current~\cite{Barnes, KDeng, Pedro1,PedroPRB2024A}. An alternative description comes from the Maxwell--Carroll--Field--Jackiw (MCFJ) electrodynamics, where the action contains a topological Chern--Simons-like term of the form  $\mathcal{L}_{\rm CFJ}\sim k_\mu A_\nu \tilde{F}^{\mu\nu}$,
with $k_\mu$ being a background four-vector \cite{CFJ,Colladay} that introduces a preferred direction in spacetime, leading to CPT violation and Lorentz symmetry breaking \cite{CFJ2, CFJ3, CFJ4, CFJ5, CFJ6, CFJ7, KM, Schreck, CPTP}. In this case, the modified Ampère's law also contains a term that acts effectively as a chiral magnetic current, $k_0 \bm B$, with the $k_0$ component playing the role of the magnetic conductivity \cite{Pedro2021}.

 Recently, studies of magnetized cold plasmas have incorporated aspects of the MCFJ electrodynamics \cite{Ribeiro23,Ribeiro24}, resulting in a chiral framework that modifies the electromagnetic dispersion relations, leading to RCP and LCP propagating modes with modified propagation and absorption regions, and optical phenomena, including enhanced birefringence, dichroism, negative refraction, and rotatory power sign reversal \cite{Ribeiro23,Ribeiro24, Ribeiro25a}.  These theoretical developments have also motivated astrophysical applications, where the interstellar medium is modeled as a chiral cold plasma. In this context, modified dispersion measures and rotation measures were derived for pulsar and fast radio burst observations, allowing stringent constraints on the CPT-odd chiral parameters \cite{Ribeiro25b,Ribeiro25c}.

Although chiral plasma electrodynamics and the propagation of electromagnetic waves in rotating plasmas have both received considerable attention, the combined influence of mechanical rotation and the chiral magnetic current on wave propagation remains unexplored. Incorporating the chiral magnetic current into the electrodynamics of rotating plasmas therefore represents a timely extension of existing theoretical frameworks. Here, we investigate the optical properties of a rotating chiral plasma, with particular emphasis on its refractive indices, birefringence, and dichroism. This work is outlined as follows.  In Sec.~\ref{Section_2}, we review the basic aspects of rotating cold plasmas within the framework established in the literature. In Sec.~\ref{section-3}, we extend this formalism to a cold, rotating chiral plasma,  investigating the resulting optical phenomena, birefringence and dichroism. Finally, Sec.~\ref{final_remarks} presents our main conclusions. {In Appendix~\ref{AppA}, we briefly discuss the generality of our method for deriving the electromagnetic   wave equation in rotating chiral plasma media.}

\section{Basics}\label{Section_2}

We take as a starting point the conventional linear theory of cold plasmas in the presence of an external magnetic background, $\bm B_0 = B_0 \hat{\bm z}$, whose corresponding electric susceptibility \cite{Gueroult23,Gueroult19} is given by
\begin{align} \label{suscep1}
\bar{\chi}_{ij} = \begin{pmatrix}
                     \bar{\chi}_{\perp} & -i \bar{\chi}_{\times} & 0\\
                     i\bar{\chi}_{\times} & \bar{\chi}_{\perp} & 0 \\
                     0 & 0 &  \bar{\chi}_{\|}
                  \end{pmatrix},   
\end{align}
in which the transversal susceptibility
\begin{align}
\bar{\chi}_{\perp} &=
\sum_{\alpha}
\frac{\omega_{p\alpha}^{2}}
{\omega_{c\alpha}^{2}-\omega^{2}}, 
\end{align}
measures how strongly the plasma is polarized in the direction perpendicular to the magnetic field. The component
\begin{align}
\bar{\chi}_{\times} &=
\sum_{\alpha}
\frac{\omega_{c\alpha}\,\omega_{p\alpha}^{2}}
{\omega\left(\omega^{2}-\omega_{c\alpha}^{2}\right)}, 
\end{align}
is associated with the optical activity, responsible for the magnetically induced rotation of the plane of polarization of the propagating wave, while
\begin{align}
\bar{\chi}_{\parallel} &=
-\sum_{\alpha}
\frac{\omega_{p\alpha}^{2}}
{\omega^{2}} ,
\end{align}
describes the electromagnetic response of the medium along the direction of the background magnetic field. Here, we have used
\begin{align} \label{frequencies}
\omega_{p\alpha} = \sqrt{\frac{n_{\alpha}q_{\alpha}^{\,2}}{m_{\alpha}\varepsilon_{0}}},  \;\;\;\;\;  \textrm{and} \;\;\;\;\;
\omega_{c\alpha}=\frac{q_{\alpha}B_{0}}{m_{\alpha}},
\end{align}
being the plasma and cyclotron frequencies, respectively, associated with the particle species (labeled by $\alpha$).

The dynamics of the electromagnetic fields in the rest frame of the rotating plasma are described by Maxwell's equations, 
\begin{align}
    & \bm \nabla  \cdot \bm B = 0 , \qquad   \bm \nabla  \times \bm E =  - \partial_t \bm B,\label{meq1} \\
    & \bm \nabla  \cdot \bm D = 0 , \qquad  \bm \nabla  \times \bm H =   \partial_t \bm D, \label{meq2} 
    %& \bm \nabla  \times \bm E =  - \partial_t \bm B, \label{meq3} \\ 
   % & \bm \nabla  \times \bm H =   \partial_t \bm D, \label{meq4} 
\end{align}
while the plasma rest frame constitutive relations read
\begin{align}
	&B_i^{\prime} = \mu_0 H_i^{\prime},  \quad  D_i^{\prime} = \epsilon_0 \epsilon_{ij}  E_j^{\prime}, \label{rc2A}
\end{align}
with
\begin{align} \label{permit1}
	\epsilon_{ij} = \delta_{ij} + \bar{\chi}_{ij} (\omega'),
\end{align}    
being the permittivity tensor corresponding to the magnetized plasma susceptibility (\ref{suscep1}).  Here, $\omega'=\omega-\Omega$ for RCP waves and $\omega'=\omega+\Omega$ for LCP waves, due to the rotational Doppler shift \cite{Garetz,Allen,Emile}, different from the relativistic Doppler effect\footnote{This frequency shift can be interpreted as the rotational analogue of the conventional Doppler effect \cite{Gueroult19, Player76}. While the usual Doppler shift originates from the relative translational motion between the wave and the observer, being associated with the linear momentum of the wave, the rotational Doppler shift arises from the mechanical rotation of the medium, being related to the angular momentum carried by the electromagnetic wave. Since the two circularly polarized modes possess opposite spin angular momentum, they experience opposite frequency shifts.}.  We now use the Lorentz transformations to rewrite the constitutive relations (\ref{rc2A}) in the laboratory frame, where the plasma is observed to be rotating with velocity $\bm{v}$. The transformed constitutive relations (Minkowski relations)  \cite{Gueroult,Gueroult19, Player76} are
\begin{align}
	& B_i= \mu_0  H_i -\dfrac{1}{c^2} \Big[\varepsilon_{ijk} \,  v_j \, \bar{\chi}_{kl} (\omega') \Big]  E_l ,  \label{rc1}\\
	&  D_i = \epsilon_0  \epsilon_{ij}  E_j + \dfrac{1}{c^2} \Big[\bar{ \chi}_{ij} (\omega') \varepsilon_{jkl}  v_k \Big] H_l. \label{rc2}
\end{align}

As a result, the propagation properties of electromagnetic waves are modified, leading to changes in the effective dielectric response and, consequently, in the dispersion relation. Restricting the analysis to first order in $\bm{\beta}\equiv\bm{v}/c$, where $\bm{v}=\bm{\Omega}\times\bm{r} = \Omega(-y,x,0)$ and $\bm{\Omega}=\Omega\,\hat{\bm z}$ denotes the angular velocity of the rotating plasma, and assuming plane-wave propagation along the $\hat{\bm z}$ direction, the following wave equation for the magnetic field of a symmetric cold electron--positron plasma is obtained after some algebra \cite{Gueroult19} (or see the Appendix~\ref{AppA} for more details):
\begin{align} \label{waveEq1}
    \begin{pmatrix}
    1 + \chi_\perp   -n^2  &  - i \chi_\times\\
     i \chi_\times &  1 + \chi_\perp   -n^2  
\end{pmatrix}    \begin{pmatrix}
    B_x \\
    B_y
\end{pmatrix}  = 0,
\end{align}
where $ n^2 = c^2 k^2 / \omega^2$ is the refractive index and 
\begin{align}
    \chi_\perp &=  \bar\chi_\perp   - \dfrac{\Omega}{\omega}  \bar \chi_\times , \\
    \chi_\times &=  \bar \chi_\times  - \dfrac{\Omega}{\omega} (\bar\chi_\parallel + \bar\chi_\perp ) . 
\end{align}
In this case, the two solutions for a non-trivial magnetic field in   \eqref{waveEq1} correspond to the refractive indices of the right-handed circularly polarized (RCP) and left-handed circularly polarized (LCP) modes, respectively, and are given by
\begin{align}
n_{r,l}^{2}(\omega) &= 1+ \bar{\chi}_{\perp}(\omega') \pm \bar{\chi}_{\times}(\omega') \nonumber\\
&\phantom{=}-\frac{\Omega}{\omega} \left[ \bar{\chi}_{\times}(\omega') \pm \bar{\chi}_{\parallel}(\omega') \pm \bar{\chi}_{\perp}(\omega') \right] . \label{usual-indices}
\end{align}
The latter provides the refractive indices associated with RCP and LCP modes, respectively, in the laboratory frame. It also indicates that polarization rotation, which can be evaluated by means of rotatory power, may occur due to the induced anisotropy (introduced by $\bar{\chi}_{\times}$ component) or due to the mechanical rotation (described by non-null $\Omega$).

\section{\label{section-3}Rotating plasma theory with chiral effects}

From this point onward, we adopt natural units, $c=\hbar=\varepsilon_0=1$. In this section, we combine the rotating plasma formalism developed in Refs.~\cite{Gueroult,Gueroult19} with the chiral cold plasma framework proposed in Ref.~\cite{Ribeiro23}. Specifically, we extend the rotating plasma approach by incorporating the chiral magnetic current of the MCFJ electrodynamics, $\bm J = \Sigma  \bm  B$.  We therefore consider a rotating chiral plasma, for which the permittivity tensor reads \cite{Ribeiro23}
\begin{align}
	\tilde \varepsilon_{ij}(\omega) = \varepsilon_{ij}(\omega) + i \dfrac{\Sigma}{\omega} \epsilon_{ikj}n_k,
\end{align}
with $\varepsilon_{ij}$ given by \eqref{permit1}, $\epsilon_{ikj}$ denotes the three-dimensional Levi-Civita symbol, and $n_k$ is the $k$th component of the dimensionless refractive-index vector $\mathbf{n}=\mathbf{k}/\omega$. Assuming wave propagation along the $\hat{\bm z}$ direction, we first consider a static chiral plasma, which is described by an effective susceptibility tensor that incorporates chiral effects into the magnetized cold plasma of \eqref{suscep1}, that is
\begin{align} \label{suscep2}
\tilde{\chi}_{ij} = \begin{pmatrix}
                     \bar{\chi}_{\perp} & -i \bar{\chi}_{\textrm{\tiny chiral}} & 0\\
                   i\bar{\chi}_{\textrm{\tiny chiral}} & \bar{\chi}_{\perp} & 0 \\
                     0 & 0 &  \bar{\chi}_{\|}
                  \end{pmatrix}  ,  
\end{align}
where 
\begin{align}
   \bar  \chi_{\textrm{\tiny chiral}} = \bar \chi_\times + \dfrac{\Sigma}{\omega} n .
\end{align}
See Ref.~\cite{Ribeiro23} for details. Since the chiral susceptibility (\ref{suscep2}) preserves the matrix structure of \eqref{suscep1}, the same steps for including rotation that lead to \eqref{waveEq1} now yield, according to Appendix \ref{AppA},
    \begin{align} \label{waveEq1B}
    \begin{pmatrix}
    1 + \tilde \chi_\perp   -n^2  &  - i \tilde\chi_\times\\
     i \tilde \chi_\times &  1 + \tilde \chi_\perp   -n^2  
\end{pmatrix}    \begin{pmatrix}
    B_x \\
    B_y
\end{pmatrix}  = 0,
\end{align}
with
\begin{align}
    \tilde \chi_\perp &=  \bar \chi_\perp - \dfrac{\Omega}{\omega} \bar  \chi_{\textrm{\tiny chiral}}, \\
    \tilde\chi_\times &=   \bar  \chi_{\textrm{\tiny chiral}} - \dfrac{\Omega}{\omega} \big( \bar\chi_{\|}  + \bar \chi_\perp \big),
\end{align}
accounting for both chiral and rotation contributions. Accordingly, the RCP and LCP refractive indices take on the form, 
\begin{align}
n_r^2 =&\;
1+\bar{\chi}_{\perp}(\omega')
+\bar{\chi}_{\times}(\omega')
+\frac{\Sigma}{\omega'}\,n_r 
\nonumber \\
&\; -\frac{\Omega}{\omega}
\left[
\bar{\chi}_{\times}(\omega')
+\frac{\Sigma}{\omega'}\,n_r
+\bar{\chi}_{\parallel}(\omega')
+\bar{\chi}_{\perp}(\omega')
\right],
\label{nr_explicit} \\
n_l^2
=&\;
1+\bar{\chi}_{\perp}(\omega')
- \bar{\chi}_{\times}(\omega')
- \frac{\Sigma}{\omega'}\,n_l 
\nonumber \\
&\;
-\frac{\Omega}{\omega}
\left[
\bar{\chi}_{\times}(\omega')
+\frac{\Sigma}{\omega'}\,n_l
-\bar{\chi}_{\parallel}(\omega')
-\bar{\chi}_{\perp}(\omega')
\right].
\label{nl_explicit}
\end{align}
respectively. These expressions represent an intermediate step toward determining the refractive indices of the chiral plasma, since the quantities $n=n(\omega)$ are still defined implicitly. To obtain them, the quadratic equations (\ref{nr_explicit}) and (\ref{nl_explicit}) are solved, yielding 
    \begin{align}
n_{r\pm}
&=X \pm
\sqrt{ 1+ X^2 + W
-\frac{\Omega}{\omega}
\left[
W
+\bar{\chi}_{\parallel}(\omega')
\right]
},
\label{nrpm}
\\
n_{l\pm}
&=
Y \pm
\sqrt{1+ Y^2 +
Z
+\frac{\Omega}{\omega}
\left[Z+\bar{\chi}_{\parallel}(\omega')
\right]
},
\label{nlpm}
\end{align}
where we have defined
\begin{align}
	X  = \frac{\Sigma}{2\omega'}
	-\frac{\Sigma\Omega}{2\omega'\omega}, \quad
	Y =- \frac{\Sigma}{2\omega'}
	-\frac{\Sigma\Omega}{2\omega'\omega}, 
		\end{align}
\begin{align}
	Z = \bar{\chi}_{\perp}(\omega')-  \bar{\chi}_{\times}(\omega')
	, \quad
	W = \bar{\chi}_{\perp}(\omega') +\bar{\chi}_{\times}(\omega').
	\end{align}
By inserting $\omega'=\omega-\Omega$ and $\omega'=\omega+\Omega$, the indices $n_{r\pm}$ and $n_{l\pm}$ reduce to 
\begin{equation}
n_{r\pm}
=
\frac{\Sigma}{2\omega} 
\pm
\sqrt{D_r(\omega) +
\left(\frac{\Sigma}{2\omega}\right)^{\!2}
}
\label{nrplus}
\end{equation}
and
\begin{equation}
n_{l\pm}=-\frac{\Sigma}{2\omega}\pm\sqrt{D_l (
\omega
)+\left(\frac{\Sigma}{2\omega}\right)^{2}}
\label{nlplus}
\end{equation}
with
\begin{align}
    D_r ( \omega ) & = 1 -
\frac{\omega_p^2\big[\omega^2 - \Omega(  3\omega  - 2\Omega + \omega_c )\big]}
{\omega\big(\omega - \Omega\big)^2\big(\omega + \omega_c - \Omega \big)}  , \\
D_l (\omega) &= 1 -\frac{\omega_p^2\big[\omega^2+\Omega(3\omega+2\Omega-\omega_c)\big]}
{\omega\big(\omega+\Omega\big)^2\big(\omega-\omega_c+\Omega\big)},
\end{align}
being, respectively, the squared refractive indices of the RCP and LCP modes in the rotating plasma without chiral magnetic current, including the Doppler effect.

Note that the indices $n_{r-}$ can take negative values, whereas the index $n_{l-}$ is strictly negative, exhibiting no real roots. The emergence of negative refraction in a system supporting the chiral magnetic current has also been reported in other works \cite{PedroPRB2024A}. 

\begin{figure}[t]
	\centering
	\includegraphics[scale=0.5]{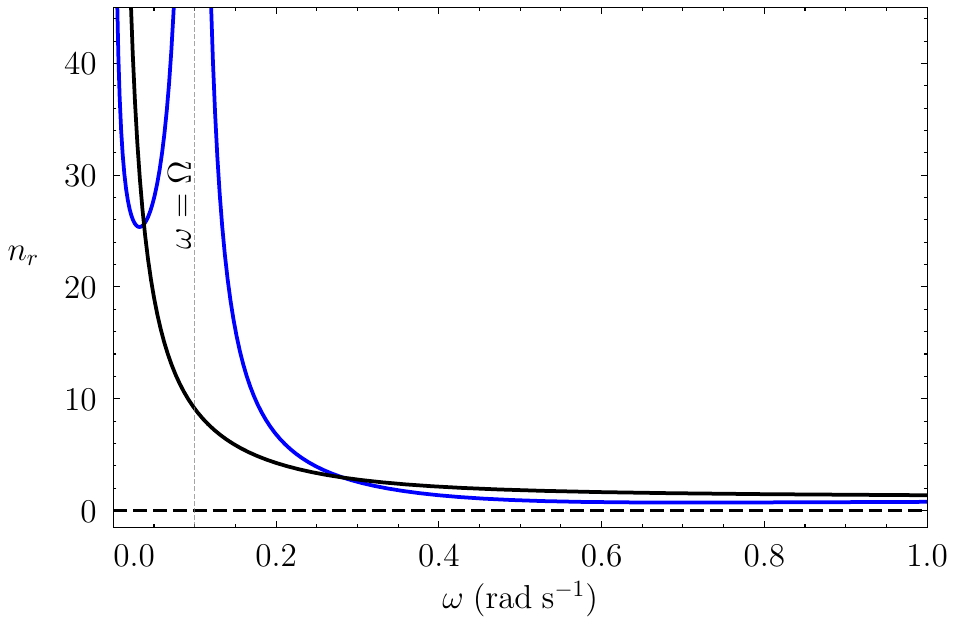}  \caption{The refractive index $n_{r+}$, given in Eq.~(\ref{nrplus}).  The solid blue line represents the real index for the purely rotating case, $\Sigma=0$ and $\Omega=0.1\omega_{p}$. The solid (dashed) black line corresponds to the real (imaginary) piece of the index for a chiral non-rotating plasma, with $\Omega=0$, $\Sigma=\omega_{p}$. It is also purely real. For both cases, we have used $\omega_{c}=\omega_{p}$,  and $\omega_{c}=1$~$\mathrm{rad}$~s$^{-1}$.} 
	\label{PLOT-index-nR-CHIRAL-and-Rotating-Comparison}%
\end{figure}

\begin{figure}[t]
	\centering
	\includegraphics[scale=0.5]{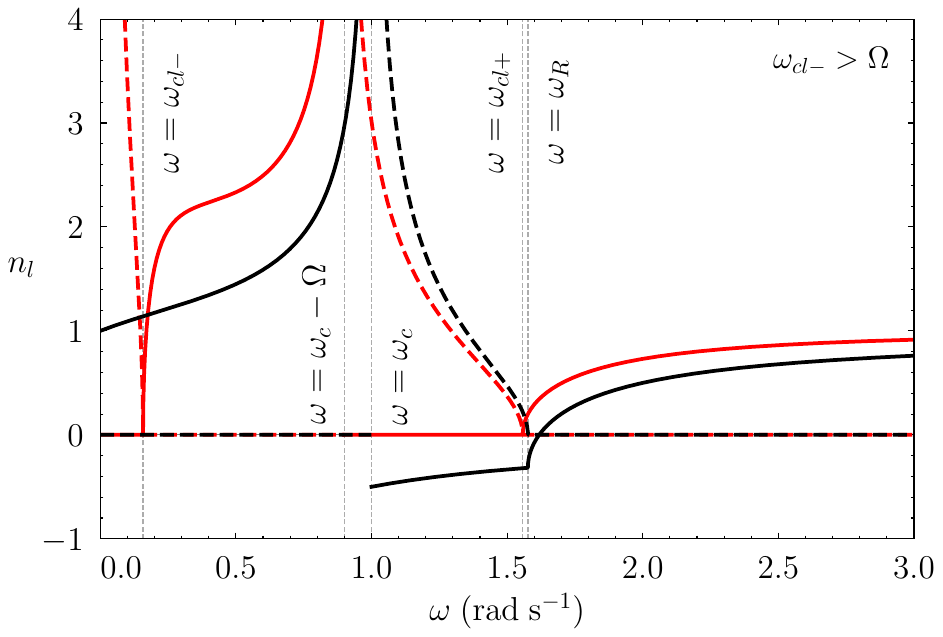}  \caption{The refractive index $n_{l+}$, given in Eq.~(\ref{nlplus}).  The solid (dashed) red line represents the real (imaginary)  part of the index for the purely rotating case, $\Sigma=0$ and $\Omega=0.1\omega_{p}$. The solid (dashed) black line corresponds to the real (imaginary) piece of the index for a chiral non-rotating plasma, with $\Omega=0$, $\Sigma=\omega_{p}$. Here, we have used $\omega_{c}=\omega_{p}$,  and $\omega_{c}=1$~$\mathrm{rad}$~s$^{-1}$.} 
	\label{PLOT-index-nL-CHIRAL-and-Rotating-Comparison}%
\end{figure}

For the particular case where the angular velocity is null, $\Omega=0$, the indices (\ref{nrplus}) and (\ref{nlplus}) recover the same ones obtained for the chiral plasma of Ref.~\cite{Ribeiro23}. On the other hand, in the absence of the chiral factor, $\Sigma=0$, Eqs.~(\ref{nrplus}) and (\ref{nlplus}) yield the same indices of \eqref{usual-indices} obtained for a rotating magnetized plasma. For these two situations, the refractive indices $n_{r+}$ and $n_{l+}$ are depicted in FIGs.~\ref{PLOT-index-nR-CHIRAL-and-Rotating-Comparison} and \ref{PLOT-index-nL-CHIRAL-and-Rotating-Comparison}, respectively, where we have used representative parameter values to illustrate the real (solid line) and imaginary (dashed lines) parts of the refractive indices. 

As shown in Fig.~\ref{PLOT-index-nR-CHIRAL-and-Rotating-Comparison}, the index $n_{r+}$ for a purely chiral case (black lines) is real and positive for all $\omega>0$, that is,  $\mathrm{Re}[n_{r+}]>0$. For the purely rotating case (blue lines), the index is also real and positive ($\mathrm{Re}[n_{r+}]>0$) over the entire frequency range, and exhibits a resonance at $\omega=\Omega$. For the index  $n_{l+}$ in the purely chiral case  (black lines), Fig.~\ref{PLOT-index-nL-CHIRAL-and-Rotating-Comparison} shows that $\mathrm{Re}[n_{l+}]>0$ in two regions, $0<\omega<\omega_{c}$ and $\omega>\omega_{R}+\Delta$, while the absorption, $\mathrm{Im}[n_{l+}]\neq0$, takes place within the interval $\omega_{c}<\omega<\omega_{R}$. Here, $\Delta$ is a small increment between $\omega_R$ and the root of $n_{l+}$. In the purely rotating situation (red lines), the index $n_{l+}$ is purely imaginary for $0<\omega<\omega_{cl-}$ and $\omega_{c}-\Omega<\omega<\omega_{cl+}$, whereas is real for $\omega_{cl-}<\omega<\omega_{c}-\Omega$ and $\omega>\omega_{cl+}$. Here, $\omega_{cl\pm}$ are roots of the index $n_{l+}$,  for which no analytical expressions were obtained.

\begin{figure}[t]
	\centering
	\includegraphics[scale=0.5]{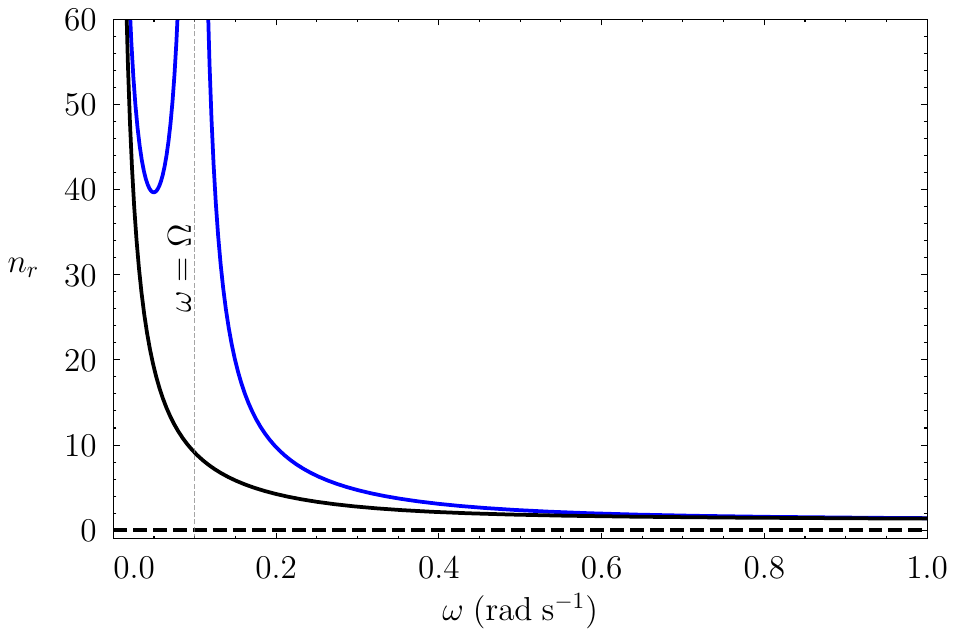}  \caption{The refractive index $n_{r+}$, given in Eq.~(\ref{nrplus}). The solid blue line represents the real index for the purely rotating chiral case, $\Sigma = \omega_{p}$ and $\Omega=0.1\omega_{p}$. The solid black line corresponds to the real index for a purely chiral plasma, with $\Omega=0$, $\Sigma=\omega_{p}$. For both cases, we have used $\omega_{c}=\omega_{p}$,  and $\omega_{c}=1$~$\mathrm{rad}$~s$^{-1}$.} 
	\label{PLOT-index-nR-CHIRAL+Rotating-Comparison}%
\end{figure}

\begin{figure}[t]
	\centering
	\includegraphics[scale=0.5]{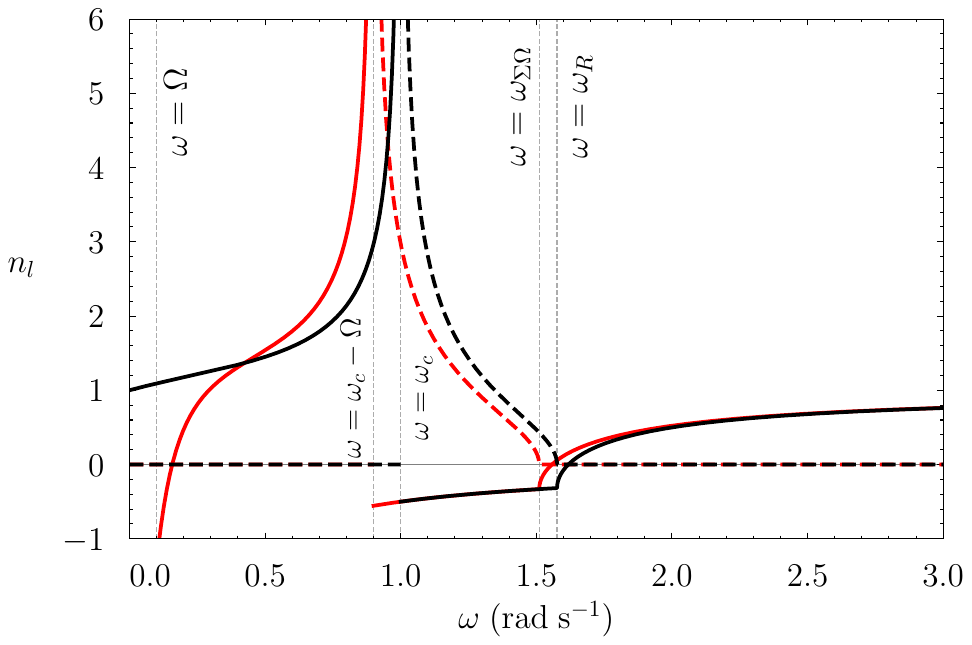}  \caption{The refractive index $n_{l+}$, given in Eq.~(\ref{nlplus}).  The solid (dashed) red line represents the real (imaginary) part of the index for the purely rotating chiral case, $\Sigma = \omega_{p}$ and $\Omega=0.1\omega_{p}$. The solid (dashed) black line corresponds to the real (imaginary) piece of the index for a purely chiral plasma, with $\Omega=0$, $\Sigma=\omega_{p}$. Here, we have used $\omega_{c}=\omega_{p}$,  and $\omega_{c}=1$~$\mathrm{rad}$~s$^{-1}$.} 
	\label{PLOT-index-nL-CHIRAL+Rotating-Comparison}%
\end{figure}

Considering now a rotating chiral plasma, with $\Omega\neq 0$ and $\Sigma\neq 0$, the index $n_{r+}$ is represented by the blue curve in Fig.~\ref{PLOT-index-nR-CHIRAL+Rotating-Comparison}, being real at all frequencies and exhibiting a resonance at $\omega=\Omega$, a general behavior similar to that of the purely rotating plasma in Fig.~\ref {PLOT-index-nR-CHIRAL-and-Rotating-Comparison}. In contrast, the index $n_{l+}$ is real for $\Omega<\omega<\omega_{c}-\Omega$ and $\omega>\omega_{r\Omega}$, and imaginary for the interval $\omega_{c}-\Omega<\omega<\omega_{r\Omega}$ (see the red lines in Fig.~\ref{PLOT-index-nL-CHIRAL+Rotating-Comparison}) presenting the same two roots $\omega_{cl\pm}$ as in the purely rotating case.

\subsection{\label{section-birefringence}Birefringence effects}

Chiral media exhibit optical activity, typically characterized by the rotation of the polarization plane (circular birefringence) arising when the RCP and LCP modes propagate with distinct phase velocities. As we can see in Eqs.~(\ref{nrplus}) and (\ref{nlplus}), the present rotating chiral system is described by different refractive indices, which imply distinct phase velocities, $v_{ph}^{r\pm}=1/n_{r\pm}$ and $v_{ph}^{l\pm}=1/n_{l\pm}$.  The circular birefringence occurs when the medium supports circularly polarized modes. It is measured by the rotatory power (RP), a coefficient defined as\footnote{It is worth noting the absence of an overall minus sign in \eqref{rotpower}.  This is a direct consequence of the convention adopted by \cite{Gueroult19} for the definition of right- and left-handed circular polarizations.}
\begin{equation}
	\delta=\frac{\omega}{2}\Bigl(\mathrm{Re}[n_{\mathrm{RCP}}]-\mathrm{Re}[n_{\mathrm{LCP}}]\Bigr),
	\label{rotpower}
	\end{equation}
	where $n_{\mathrm{RCP}}$ and $n_{\mathrm{LCP}}$ represent the refractive indices associated with the RCP and LCP waves, respectively. Such a coefficient must be considered under frequency regimes in which both indices are positive and purely real, with $\mathrm{Re}[n]\neq0$ and $\mathrm{Im}[n]=0$, which ensures propagating waves (without losses) in the same direction with positive phase velocities. For this analysis, we consider the refractive indices $n_{r+}$ and $n_{l+}$, given in Eqs.~(\ref{nrplus}) and (\ref{nlplus}),  for which the associated RP is 
 \begin{equation}
\delta=-\frac{\omega}{2}\Bigl(\mathrm{Re}[n_{l+}]-\mathrm{Re}[n_{r+}]\Bigr) .
\label{rotpower2}
\end{equation}

\begin{figure}[t]
 	\centering
 	\includegraphics[scale=0.5]{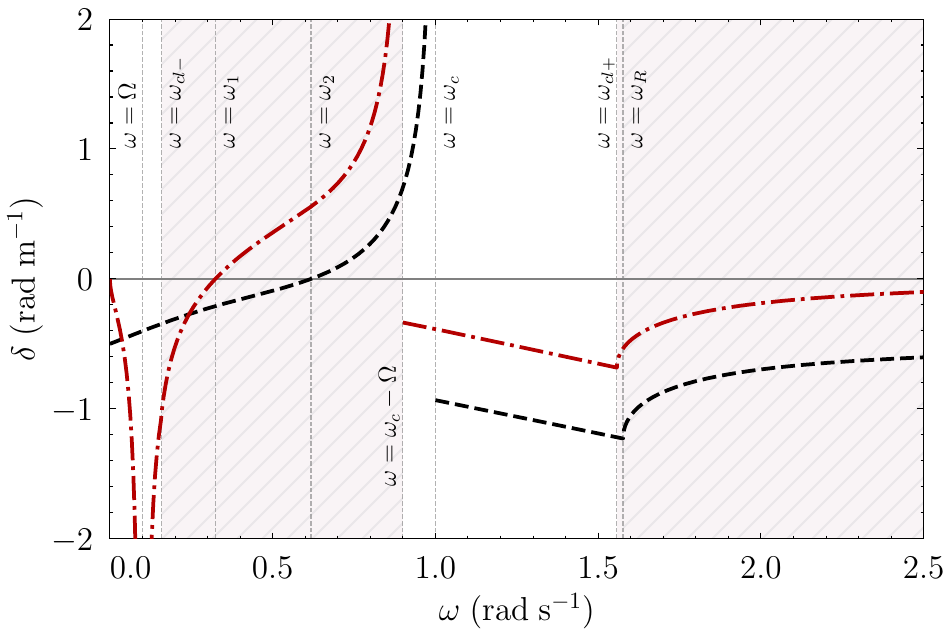}  \caption{The RP of Eq. (\ref{rotpower2}) defined by the refractive indices $n_{r+}$ and $n_{l+}$.  The dot-dashed red line represents the pure rotating case, $\Sigma=0$ and $\Omega=0.1\omega_{p}$. The dashed black line corresponds to the RP for a chiral non-rotating cold plasma, $\Omega=0$, $\Sigma=\omega_{p}$. For both cases, we have used $\omega_{c}=\omega_{p}$ and $\omega_{c}=1$~$\mathrm{rad}$~s$^{-1}$.} 
 	\label{PLOT-RP-1}%
 \end{figure}

In Fig.~\ref{PLOT-RP-1} we separately examine the effects of the chiral parameter $\Sigma$ and of the angular velocity $\Omega$ on the RP  given by \eqref{rotpower2}. For a rotating magnetized plasma in the absence of the chiral conductivity, $\Sigma=0$, and with $\Omega\neq0$, the indices $n_{r+}$ and  $n_{l+}$ are real and positive in the regime $\omega_{cl-}<\omega<\omega_{c}-\Omega$ and $\omega>\omega_{cl+}$, as seen in Figs.~\ref{PLOT-index-nR-CHIRAL-and-Rotating-Comparison} and \ref{PLOT-index-nL-CHIRAL-and-Rotating-Comparison}. Such regions, highlighted in shaded color in Fig.~\ref{PLOT-RP-1}, define the associated RP depicted by the dot-dashed red line, undergoing a sign reversal at $\omega=\omega_{1}$.  On the other hand, the dashed black line corresponds to the RP for a nonrotating chiral plasma, $\Omega=0$ and $\Sigma\neq0$, being defined in the intervals $0<\omega<\omega_{c}$ and $\omega>\omega_{R}$, where a RP reversion occurs at $\omega=\omega_{2}$, with 
\begin{equation}
\omega_{2} = \sqrt{\omega_c^2 +\frac{\omega_p^2}{2} \left( 1 - \frac{\sqrt{4\omega_c^2 + \Sigma^2}}{\Sigma} \right)}.\label{rev-prd23}
\end{equation}Such a sign reversion is a peculiar feature already reported in both chiral and rotating plasmas~\cite{Gueroult,Ribeiro23}, being also found in bi-isotropic systems supporting chiral magnetic current and anomalous Hall current~\cite{Pedro2022,Alex2025}. The RPs of Fig.~\ref{PLOT-RP-1} are also endowed with resonances.

For the rotating nonchiral case (red dash-dotted curve), the resonances occur at $\omega=\Omega$ and $\omega=\omega_c-\Omega$. For the nonrotating chiral case (black dashed curve), the resonance occurs at $\omega=\omega_c$. These resonances occur at the zeros of the denominators of the terms inside the square root of the refractive indices $n_{r+}$ and $n_{l+}$ in Eqs.~(\ref{nrplus}) and (\ref{nlplus}). The shaded hatched regions represent frequency bands in which both cases exhibit well-defined RPs.

  \begin{figure}[t]
 	\centering
 	\includegraphics[scale=0.5]{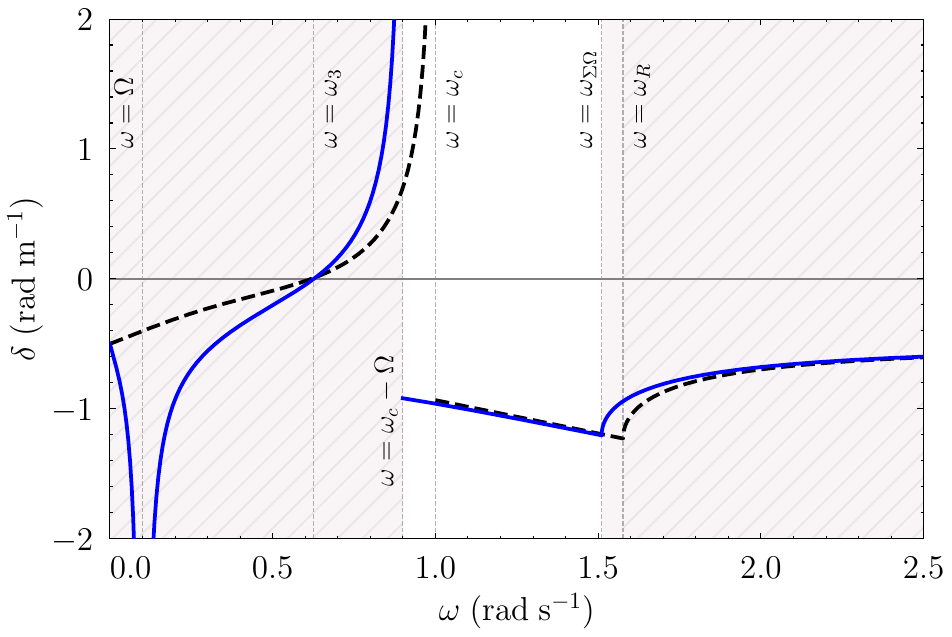}  \caption{The solid blue line represents the RP of Eq.~(\ref{rotpower2}) for a rotating chiral plasma, $\Omega=0.1\omega_{p}$. The dashed black line corresponds to the RP for a nonrotating chiral plasma, $\Omega=0$. Here, we have used $\omega_{c}=\omega_{p}$, $\Sigma=\omega_{p}$, and $\omega_{c}=1$~$\mathrm{rad}$~s$^{-1}$ for both cases.} 
 	\label{PLOT-RP-2}%
 \end{figure}
   \begin{figure}[t]
 	\centering
 	\includegraphics[scale=0.5]{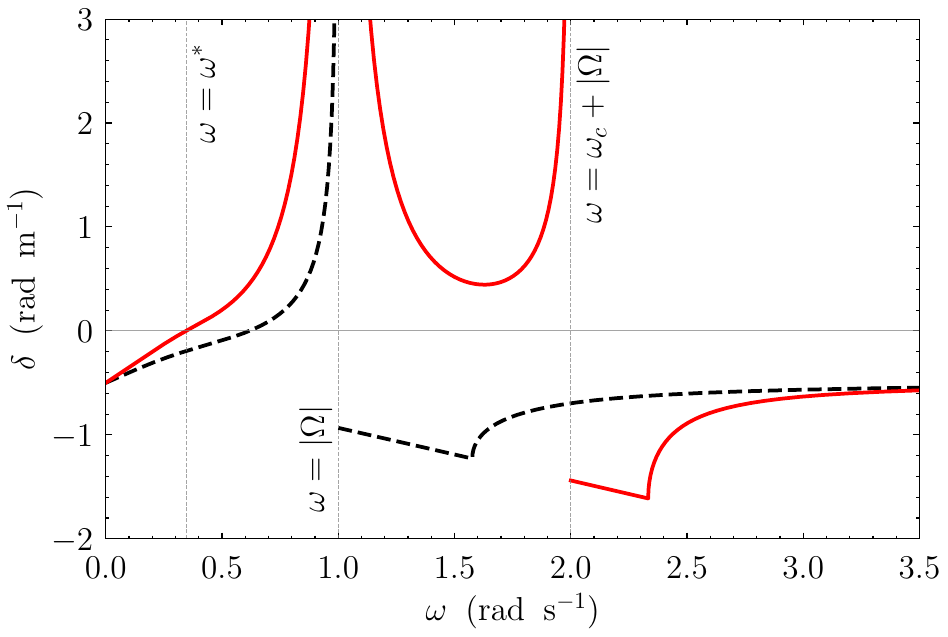}  \caption{The solid red line represents the RP (\ref{rotpower2}) for a rotating chiral plasma, with  $\Omega=-\omega_{p}$, $\Sigma=\omega_{p}$. The dashed black line corresponds to the usual RP for a nonrotating chiral plasma, $\Omega=0$, $\Sigma=\omega_{p}$. Here we use $\omega_{c}=\omega_{p}$  and $\omega_{c}=1$~$\mathrm{rad}$~s$^{-1}$.}
 	\label{PLOT-RP-3}%
 \end{figure}

Considering now the scenario of a rotating chiral plasma, $\Sigma\neq0$ and $\Omega\neq0$, whose RP (\ref{rotpower2}) is defined for the regions $0<\omega<\omega_{c}-\Omega$ and $\omega>\omega_{\Sigma\Omega}$ (highlighted in the shaded zone of Fig.~\ref{PLOT-RP-2}). One notices a negative RP within the range $0<\omega < \omega_{3}$, and positive RP for $\omega_{3}<\omega<\omega_{c}-\Omega$, as illustrated by the solid blue line. Furthermore, for $\omega>\omega_{c}-\Omega$, the RP is always negative, exhibiting a similar behavior to the RP for nonrotating chiral plasmas (see the dashed black line). The RP reversion now occurs at $\omega=\omega_{3}$, a frequency very close to $\omega_{2}$, at which the purely chiral plasma RP changes sign.  Thus, the joint effect of chirality on the rotating plasma slightly increases the reversal frequency. The shaded hatched regions indicate the frequency bands where both the rotating chiral plasma and the purely chiral case exhibit well-defined RPs.

The birefringence coefficient of a chiral plasma rotating in the opposite direction, $\Omega<0$, is also examined. The corresponding RP is illustrated in Fig.~\ref{PLOT-RP-3}, whose reversion takes place for $\omega=\omega^{*}$. Furthermore, the resonances ($\delta \to \infty$) occur now at $\omega=\lvert\Omega\rvert$ and $\omega=\omega_{c}+\lvert\Omega\rvert$, which may be used to infer the corresponding angular velocity and magnetic field.
 
\begin{figure}[h]
 	\centering
 	\includegraphics[scale=0.5]{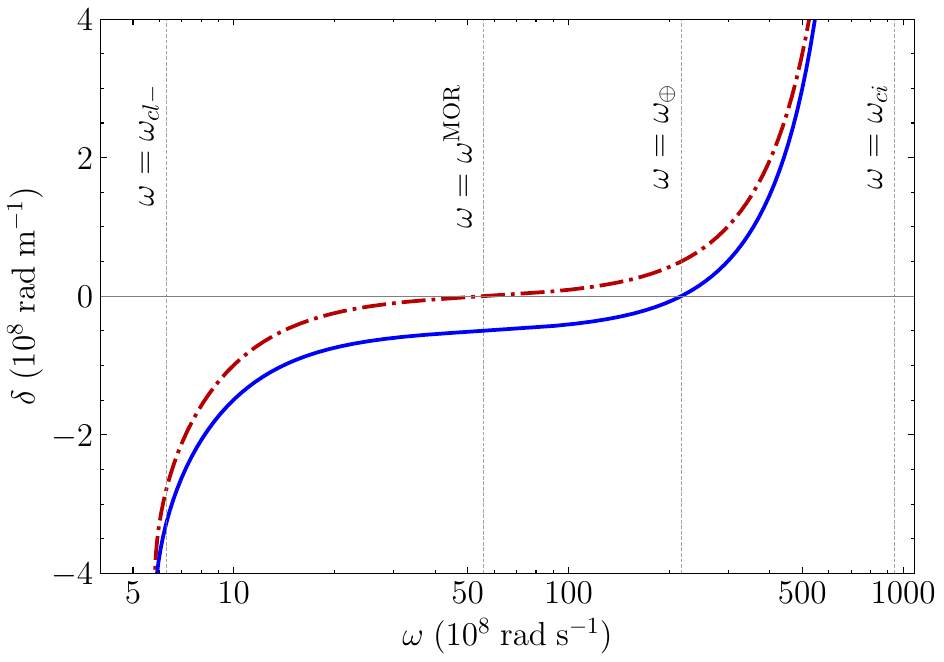}  \caption{The RP in Eq.~(\ref{rotpower2}) is shown for low- and intermediate-frequency ranges using two sets of parameter values. The solid blue line represents the rotating chiral plasma ($\Omega\neq0$, $\Sigma\neq0$), while the {dot-dashed red} line corresponds to the rotating magnetized plasma ($\Omega\neq0$, $\Sigma=0$). The plasma  parameters are those employed in Fig.~1 of Ref.~\cite{Gueroult},  			with $n_e=10^{20}\,\mathrm{m}^{-3}$, $B_0=10^3\,\mathrm{T}$,  $\Omega=6.28\times10^{2}\,\mathrm{rad\,s^{-1}}$, and $\Sigma=10^{8}\mathrm{rad~s^{-1}}$. The corresponding  			cutoff and crossover angular frequencies are   			{$\omega_{cl-}\simeq6.28\times10^{8}\,\mathrm{rad\,s^{-1}}$} and  			{$\omega^{\textrm{MOR}}\simeq6.28\times10^{9}\,\mathrm{rad\,s^{-1}}$},  respectively. The ion cyclotron frequency is $\omega_{ci}\simeq9.42\times10^{10}\,\mathrm{rad\,s^{-1}}$.} 
 	\label{PLOT-RP-4}%
 \end{figure}

\begin{figure}[h]
	\centering
	\includegraphics[scale=0.5]{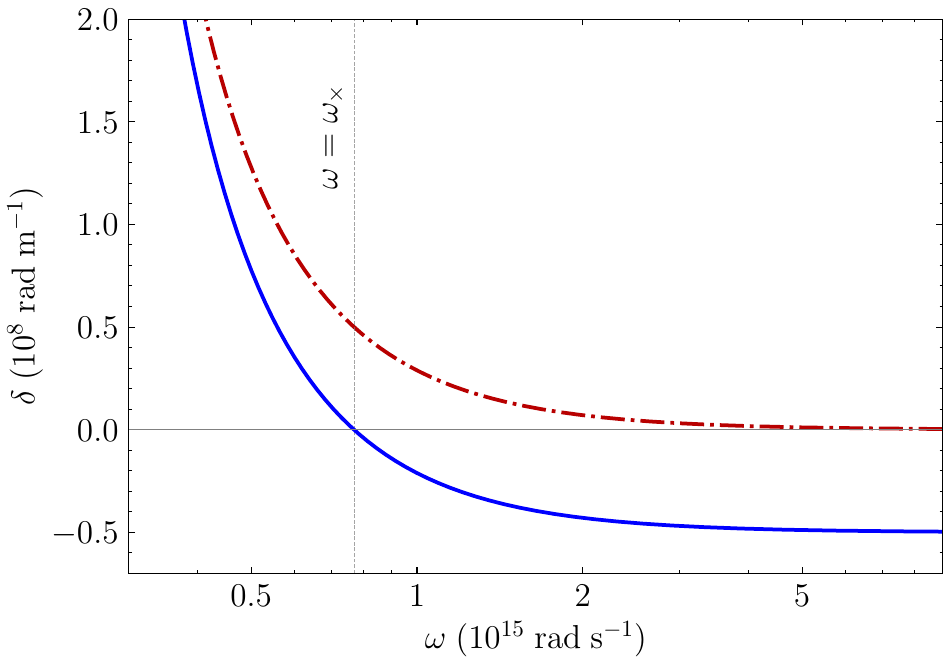}  \caption{The RP of Eq.~(\ref{rotpower2}) for high-frequency range using two sets of parameter values. The solid blue line represents the rotating chiral plasma ($\Omega\neq0$, $\Sigma\neq0$), while the {dot-dashed red} line corresponds to the rotating magnetized plasma ($\Sigma=0$). The plasma 	parameters are those employed in FIG.~1 of Ref.~\cite{Gueroult}, with $n_e=10^{20}\,\mathrm{m}^{-3}$, $B_0=10^3\,\mathrm{T}$, $\Omega=6.28\times10^{2}\,\mathrm{rad\,s^{-1}}$, and $\Sigma=10^{8}\mathrm{rad~s^{-1}}$. The corresponding  cutoff and crossover angular frequencies are {$\omega_{cl-}\simeq6.28\times10^{8}\,\mathrm{rad\,s^{-1}}$} and {$\omega^{\textrm{MOR}}\simeq6.28\times10^{9}\,\mathrm{rad\,s^{-1}}$}, respectively. The ion cyclotron frequency is $\omega_{ci}\simeq9.42\times10^{10}\,\mathrm{rad\,s^{-1}}$. }
	\label{PLOT-RP-5}%
\end{figure}

The RP plots presented so far have been obtained using general parameter values, which are not necessarily representative of a specific physical plasma system. To investigate the optical behavior of magnetized plasmas more realistically, typical parameter values should be used. In this sense, we consider a rotating electron-ion plasma immersed in a uniform magnetic field, characterized by typical plasma conditions involving the particle density, magnetic field strength, angular rotation frequency, and chiral parameter, whose numerical values are {shown} in the caption of Figs.~\ref{PLOT-RP-4} and \ref{PLOT-RP-5}. For these plasma parameters, the RP profile exhibits a sign reversal at  ${\omega_{\otimes}}$, located in the regime {$\omega_{cl-} < \omega_{\otimes}<\omega_{ci}$,} as shown in Fig.~\ref{PLOT-RP-4}. This reversal frequency differs from the  MOR crossover frequency, 	$\omega^{(\rm{MOR})}$, obtained for a nonchiral rotating plasma in Ref.~\cite{Gueroult19}, indicating that the chiral parameter shifts the reversion point, as illustrated by the solid blue line in Fig.~\ref{PLOT-RP-4}.

The new inversion frequency ${\omega_{\otimes}}$ shown in FIG.~\ref{PLOT-RP-4} can be determined using the same approximations employed in Ref.~\cite{Gueroult} to obtain the frequency $\omega^{\textrm{MOR}}$. To this end, we consider a plasma composed of electrons and singly charged positive ions, with $n_e=n_i$, and introduce the parameter
\begin{align}
    \eta^2 \equiv \frac{m_e}{m_i}.
\end{align}
Since ions are much heavier than electrons, one can assume that $\eta^2 \ll 1$. Under this approximation, the plasma and cyclotron frequencies, defined in  \eqref{frequencies}, satisfy the following relations:
\begin{align}
    \omega_{pi}^2 &= \eta^2 \omega_{pe}^2, \label{wps} \\
    \omega_{ci} &= \eta^2 \omega_{ce}. \label{wcs}
\end{align}

  We now focus on the frequency regime $\Omega \ll \omega \ll \omega_{ci} \ll \omega_{ce}$. In addition, Eqs.~(\ref{wps}) and (\ref{wcs}) imply that $\omega_{pi}^2 \ll \omega_{pe}^2$. In this setting, the susceptibility components can be expressed in approximate forms.
First, since $\omega' \ll \omega_{ci},\omega_{ce}$, we can expand $\bar{\chi}_\times(\omega')$ up to first order in $\omega'$. The leading contribution is then given by
\begin{align}
\label{chitimes1}
    \bar{\chi}_\times(\omega')
    \approx
    -\frac{\omega_{pi}^2}{\omega_{ci}^3}\,\omega'.
\end{align}
Next, using the condition $\eta^2 \ll 1$, we find that the leading contribution to the longitudinal susceptibility takes the form
\begin{align}
\label{chiparal1}
    \bar{\chi}_\parallel(\omega')
    \approx
    -\frac{\omega_{pe}^2}{\omega'^2}.
\end{align}
Finally, similar considerations allow us to approximate the transverse susceptibility as
\begin{align}
\label{chiorto1}
    \bar{\chi}_\perp(\omega')
    \approx
    \frac{\omega_{pi}^2}{\omega_{ci}^2}.
\end{align}
We now consider the Doppler frequency shifts $\omega'=\omega\pm\Omega$ in these approximate expressions. Since $\Omega\ll\omega$, the leading-order functional forms of Eqs.~(\ref{chitimes1}), (\ref{chiparal1}), and (\ref{chiorto1}) remain unchanged when expressed in terms of $\omega$, regardless of the sign of the Doppler shift. These  assumptions allow us to derive an approximate expression for the inversion frequencies.

For a rotating electron-ion plasma with chiral magnetic current, the refractive indices
$n_{r+}$ and $n_{l+}$ retain the same forms given in
Eqs.~(\ref{nrplus}) and (\ref{nlplus}). However, under the
approximations discussed above, the functions $D_r(\omega)$
and $D_l(\omega)$ are given by
\begin{align}
\label{Dr}
    D_r(\omega) \approx &\;
    1 + \frac{\omega_{pi}^2}{\omega_{ci}^2}
    \left(1-\frac{\omega}{\omega_{ci}}\right)
    \nonumber \\
    &\; - \frac{\Omega}{\omega}
    \left[
    \frac{\omega_{pi}^2}{\omega_{ci}^2}
    \left(1-\frac{\omega}{\omega_{ci}}\right)
    -\frac{\omega_{pe}^2}{\omega^2}
    \right],
\end{align}
and
\begin{align}
\label{Dl}
    D_l(\omega) \approx &\;
    1 + \frac{\omega_{pi}^2}{\omega_{ci}^2}
    \left(1+\frac{\omega}{\omega_{ci}}\right)
    \nonumber \\
    &\; - \frac{\Omega}{\omega}
    \left[
    -\frac{\omega_{pi}^2}{\omega_{ci}^2}
    \left(1+\frac{\omega}{\omega_{ci}}\right)
    +\frac{\omega_{pe}^2}{\omega^2}
    \right].
\end{align}

The inversion condition requires the rotatory power to vanish
at a frequency  $\omega_{\otimes}>0$. Therefore, the refractive indices
must satisfy $n_l(\omega_{\otimes})=n_r(\omega_{\otimes}) \equiv n_*$.
Substituting this condition into the quadratic equations
for $n_{r+}$ and $n_{l+}$, and adding the resulting
expressions, we obtain
\begin{align}
    n_{*}=
 \sqrt{\frac{D_l({\omega_{\otimes}})+D_r({\omega_{\otimes}})}{2}} .
    \label{sol1}
\end{align}
On the other hand, subtracting these equations yields
\begin{align}
    D_l({\omega_{\otimes}})-D_r({\omega_{\otimes}})
    =\frac{2\Sigma}{{\omega_{\otimes}}}n_{*}  .
    \label{sol2}
\end{align}
Combining Eqs.~(\ref{sol1}) and (\ref{sol2}), we obtain
an inversion condition expressed directly in terms of
$D_r$ and $D_l$:
\begin{align}
    D_l({\omega_{\otimes}})-D_r({\omega_{\otimes}})
    =
    \frac{2\Sigma}{{\omega_{\otimes}}}
    \sqrt{\frac{D_l({\omega_{\otimes}})+D_r({\omega_{\otimes}})}{2}}  .
    \label{restrição}
\end{align}
Substituting Eqs.~(\ref{Dr}) and (\ref{Dl}) into
\eqref{restrição} and retaining the leading-order
contributions, we arrive at
\begin{align}
    \left(\frac{\omega_{pi}^2}{\omega_{ci}^3}\right)
    ({\omega_{\otimes}})^4
    -
    \Sigma\sqrt{1+\frac{\omega_{pi}^2}{\omega_{ci}^2}}
     ({\omega_{\otimes}})^2
    -
    \Omega\omega_{pe}^2
    \approx 0.
\end{align}

Since all the parameters involved are positive, this
equation has one positive and one negative solution
for $(\omega_2)^2$. The physically relevant positive
solution gives the inversion frequency as 
\begin{align} \label{corte}
({\omega_{\otimes}})^{2} \approx \frac{\omega_{ci}^{3}}{2\omega_{pi}^{2}} \left(
   S
    +
    \sqrt{
  S^{2}
    +
    4\Omega\omega_{pe}^2
    \frac{\omega_{pi}^2}{\omega_{ci}^3}
    } \right)
\end{align}
with
\begin{align}
S&=\Sigma \sqrt{1+\frac{\omega_{pi}^{2}}{\omega_{ci}^{2}}}. 
\end{align}

If the transverse contribution is sufficiently small,
we may use the approximation
$1+\omega_{pi}^2/\omega_{ci}^2\approx 1$.
However, keeping this contribution explicitly allows
us to consider situations in which such an approximation
is not valid.
It is also interesting to note that, in the absence
of  chiral magnetic current, one recovers
\begin{align}
    \lim_{\Sigma\to 0} {\omega_{\otimes}}
    =
    \left(
    \frac{\Omega\omega_{pe}^2\omega_{ci}^3}
    {\omega_{pi}^2}
    \right)^{1/4}
    \approx \omega^{\textrm{MOR}},
\end{align}
which corresponds to the cutoff frequency of a rotating
plasma without chiral parameter, as obtained in Ref.~\cite{Gueroult}.

In the high-frequency regime, a second reversal frequency emerges above the electron cyclotron frequency $\omega_{ce}$. In this limit, the refractive indices given by Eqs.~(\ref{nrplus}) and (\ref{nlplus}) can be expanded as
 \begin{equation}
 	n_{r,l+} \approx 1\pm\frac{\Sigma}{2\omega}+\frac{1}{8\omega^{2}}\left(\Sigma^{2}-4\omega_{p\alpha}^{2}\right)\pm\frac{\omega_{c\alpha}\omega_{p\alpha}^{2}}{2\omega^{3}},\label{expansion}
 \end{equation}
leading to the following RP coefficient:
 \begin{equation}
 	\delta \approx -\frac{\Sigma}{2}+ \frac{\omega_{c\alpha}\omega_{p\alpha}^{2}}{2\omega^{2}}.
 \end{equation}
 In this regime, the RP reversion occurs for the frequency 
 \begin{equation}
 \label{corte-3}
 {\omega_{\times}} \approx \left(\frac{\lvert\omega_{ce}\rvert\omega_{pe}^{2}-\omega_{ci}\omega_{pi}^{2}}{\Sigma}\right)^{1/2}.
 \end{equation}
It is worth noting that, within this high-frequency expansion, the RP is modified solely by the chiral contribution $\Sigma$, since the effects associated with the mechanical rotation of the plasma do not appear at the leading order. Therefore, this second RP reversal is a direct consequence of the chiral factor $\Sigma$ considered in this work.

 \subsection{Dichroism}
Circular dichroism arises in media with complex refractive 
	indices, where left- and right-handed circularly polarized 
	waves undergo different degrees of absorption. This phenomenon is 
	quantified by the dichroism coefficient \cite{Fowles, Ribeiro23}, given by
\begin{equation}
	\delta_{d}=\frac{\omega}{2}\Bigl(\mathrm{Im}[n_{\mathrm{RCP}}]-\mathrm{Im}[n_{\mathrm{LCP}}]\Bigr).
	\label{Dichroism}
	\end{equation}
Considering  the indices $n_{r+}$ and $n_{l+}$, the corresponding dichroism coefficient is explicitly written as
	\begin{equation}
	\delta_{d}=\frac{\omega}{2}\mathrm{Im}\Big[\frac{\Sigma}{\omega}+\sqrt{R_{+}}-\sqrt{R_{-}}\Big],
	\label{Dichroism3}
	\end{equation}
where 
\begin{equation}
	R_{\pm}\left(\omega\right)= D_{r,l}+
	\left(\frac{\Sigma}{2\omega}\right)^{\!2}
	 .
	\end{equation}

\begin{figure}[H]
 	\centering
 	\includegraphics[scale=0.5]{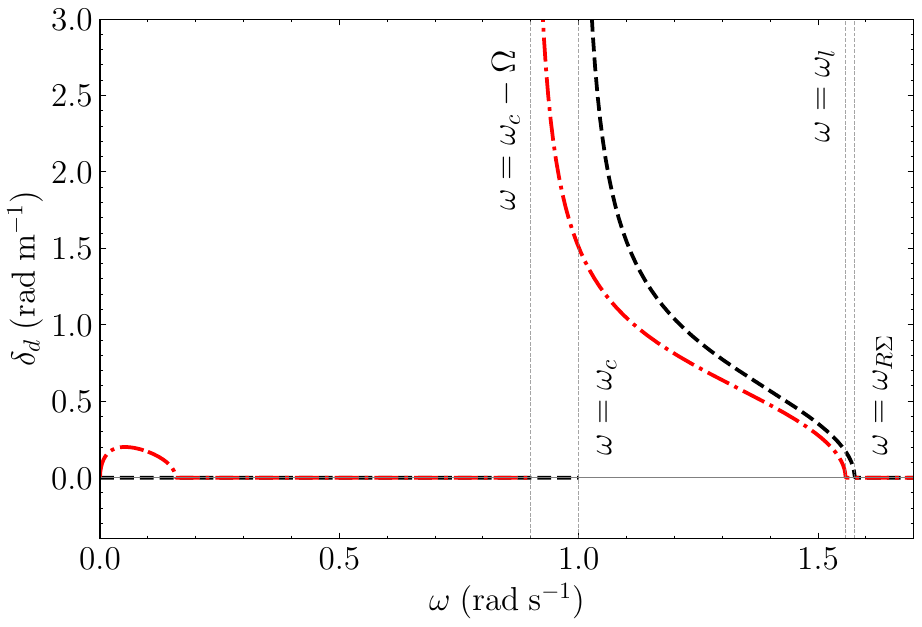}  \caption{The dot-dashed red line represents the dichroism coefficient (\ref{Dichroism3}) for a purely rotating plasma,  $\Omega\neq 0$, $\Sigma=0$. The dashed black line corresponds to the dichroism coefficient for a non-rotating chiral cold plasma, $\Sigma\neq 0$, $\Omega=0$. Here, we use $\omega_{c}=\omega_{p}$, $\Sigma=\omega_{p}$,  $\Omega=0.1\omega_{p}$, and $\omega_{c}=1$~$\mathrm{rad}$~s$^{-1}$.} 
 	\label{PLOT-DC-1}%
 \end{figure}

The Fig.~\ref{PLOT-DC-1} illustrates the general behavior of the 
	dichroism coefficient~(\ref{Dichroism3}) for two distinct cases: 
	a rotating nonchiral plasma, with $\Omega \neq 0$, $\Sigma = 0$ (dot-dashed red line), and a non-rotating chiral plasma, with $\Omega = 0$, $\Sigma \neq 0$ (black dashed line). In the former case, the 
	coefficient is nonvanishing over the frequency intervals 
	$0 < \omega < \omega_{r}$ and $\omega_{c} - \Omega < \omega < 
	\omega_{l}$, whereas in the latter it is nonvanishing only over 
	$\omega_{c} < \omega < \omega_{R\Sigma}$. This plot shows that the chiral factor and the rotation produce similar qualitative effects on the dichroism behavior.
	
 \begin{figure}[h]
 	\centering
 	\includegraphics[scale=0.5]{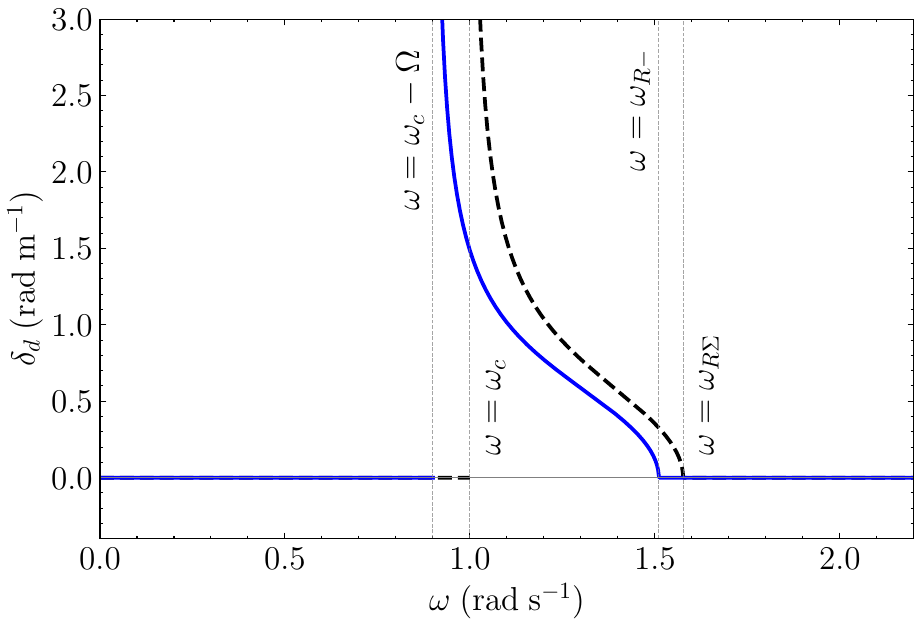}  \caption{The solid blue line represents the dichroism coefficient (\ref{Dichroism3}) for a rotating chiral plasma. The dashed black line corresponds to the dichroism coefficient for a nonrotating chiral cold plasma, with $\Omega=0$. Here we use $\omega_{c}=\omega_{p}$, $\Sigma=\omega_{p}$, $\Omega=0.1\omega_{p}$, and $\omega_{c}=1$~$\mathrm{rad}$~s$^{-1}$.}
 	\label{PLOT-DC-2}%
 \end{figure}

Finally, for a rotating chiral plasma, the coefficient (\ref{Dichroism3}) is illustrated by the solid blue line in Fig.~\ref{PLOT-DC-2}, which is non-null only in the interval $\omega_{c}-\Omega < \omega < \omega_{R-}$. This is a displaced region relative to the non-rotating chiral plasma, for which non-null dichroism occurs in the interval $\omega_{c} < \omega < \omega_{R\Sigma}$. Furthermore, the non-null chiral factor now can mitigate or suppress the dichroism observed in a purely rotating plasma for $0< \omega < \omega_{r}$, as one can see by comparing the dot-dashed red line of Fig.~\ref{PLOT-DC-1} and the solid blue curve of Fig.~\ref{PLOT-DC-2}. This suppression provides another optical signature that may be used to infer the presence of a chiral contribution in rotating plasmas.

\section{\label{final_remarks}Final Remarks}

\begin{table*}[t!]

\centering
\caption{Propagation properties of rotating and chiral cold plasmas
for Faraday configuration $({\bf k}\parallel{\bf B}_0)$.}

\begin{tabular}{C{2cm} C{4.5cm} C{4.5cm} C{6.1cm}}
\toprule[0.8pt]\midrule

& \textbf{Rotating non-chiral plasma}
& \textbf{Non-rotating chiral plasma}
& \textbf{Rotating chiral plasma} \\[0.5ex]

& ($\Sigma=0$, $\Omega\neq0$)
& ($\Sigma\neq0$, $\Omega=0$)
& ($\Sigma\neq0$, $\Omega\neq0$) \\[0.5ex]

\midrule

Birefringence
& Rotatory power due to mechanical rotation
($\Omega\neq0$)
& Rotatory power due to the chiral factor
($\Sigma\neq0$)
& Rotatory power due to both mechanical rotation
($\Omega\neq0$) and chiral parameter
($\Sigma\neq0$) \\[0.5ex]

\midrule

RP reversal
& Yes, at $\omega_1$
&  Yes, at $\omega_{2}$, given by Eq.~(\ref{rev-prd23})
& Yes, at ${\omega_{\otimes}}$ of Eq.~(\ref{corte}), a consequence of the interplay between  mechanical rotation and chirality;
and at $\omega={\omega_{\times}}$ of Eq.~(\ref{corte-3}), induced by chiral contribution in the high-frequency regime.   \\[0.5ex]

\midrule

RP resonances
& $\omega=\Omega$ and $\omega=\omega_c-\Omega$
& $\omega=\omega_c$
& $\omega=\Omega$ and $\omega=\omega_c-\Omega$
for $\Omega>0$ \\[0.5ex]

\midrule

Absorption
& Yes (dichroism)
& Yes (dichroism)
& Yes (dichroism), coefficient given by \eqref{Dichroism3}
\\[0.5ex]

\midrule

Dichroism regions
& $0<\omega<\omega_r$ and
$\omega_c-\Omega<\omega<\omega_l$
& $\omega_c<\omega<\omega_{R\Sigma}$
& $\omega_c-\Omega<\omega<\omega_{R-}$ \\[0.5ex]

\midrule

Optical signature
& Mechanical rotation produces MOR
& Chiral factor modifies birefringence and dichroism,
yielding new RP reversal frequency $\omega_{2}$
& Modification of the usual MOR inversion frequency and occurrence of additional RP reversal.  \\[0.5ex]

\midrule\bottomrule[0.8pt]

\label{tab:comparison-rotating-chiral}
\end{tabular}
 \end{table*}

In this work, we have investigated electromagnetic properties of cold rotating chiral plasmas, considering the effects of mechanical rotation and chiral magnetic current. Starting from the Maxwell equations, constitutive relations and plasma permittivities, we have obtained the refractive indices and the corresponding propagating modes, which allow us to describe optical signatures (birefringence, dichroism, {and} rotatory power reversal). Such effects were {examined in three main scenarios:  (i) rotating non-chiral plasma; (ii) non-rotating chiral plasma; and (iii) rotating chiral plasma, the latter highlighting} the interplay between mechanical rotation and the chiral factor.

 In Sec.~\ref{Section_2}, we revisited the basic procedure to introduce rotation in the plasma by means of anisotropic constitutive relations, yielding the refractive indices modified by the angular velocity, $\Omega$. In Sec.~\ref{section-3}, we have addressed the rotating chiral plasma, achieving the modified dispersion relations and refractive indices associated with the right- and left-handed circularly polarized modes (RCP and LCP waves). It was argued that a non-null chiral factor $\Sigma$ modifies the propagation properties of the rotating modes, yielding distinct optical effects involving birefringence and absorption.

Regarding the rotatory power (RP) discussed in Sec.~\ref{section-birefringence}, the reversal frequency associated with the purely rotating plasma is {lower than that} of the pure chiral plasma, as illustrated in Figs.~\ref{PLOT-RP-1} for general parameter values. {The rotating chiral plasma also exhibits RP reversal at $\omega=\omega_3$, as shown in Fig.~\ref{PLOT-RP-2}. This frequency lies very close to $\omega_2$, given by Eq.~(\ref{rev-prd23}), which marks the RP reversal in the purely chiral plasma {(with no mechanical rotation)}.}

{The} Fig.~\ref{PLOT-RP-4} represents {the RP of} the rotating chiral plasma for the regime $\Omega \ll \omega \ll \omega_{ci} \ll \omega_{ce}$, for which, under reasonable assumptions, we have derived an approximate expression for this frequency, ${\omega_{\otimes}}$, given by \eqref{corte}, which also recovers the usual MOR crossover frequency in the absence of the chiral contribution. 
Using the parameter values adopted in Fig.~\ref{PLOT-RP-4}, \eqref{corte} yields ${\omega_{\otimes}} \approx 2.23 \times 10^{10}$ rad s$^{-1}$. This result is in good agreement with the numerical value ${\omega_{\otimes}} \approx 2.17 \times 10^{10}$ rad s$^{-1}$, with a relative difference of approximately 2.8\%. This small difference arises from the approximations employed in deriving  \eqref{corte}, and can be further reduced by considering parameter values for which $\omega'/\omega_{ci}$ is smaller. 

We also emphasize  the occurrence of a second RP reversal in the high-frequency regime, at ${\omega_{\times}}$, arising from the chiral contribution.
Using the same parameter values as in Fig.~\ref{PLOT-RP-4},
\eqref{corte-3} yields
${\omega_{\times}} \approx 7.48\times10^{14}\,\mathrm{rad\,s^{-1}}$,
while the numerical result obtained from the full refractive indices
used to generate Fig.~\ref{PLOT-RP-5}, is ${\omega_{\times}} \approx 7.68\times10^{14}\,\mathrm{rad\,s^{-1}}$, with a relative difference is approximately $2.60\%$, using the same criterion as in the low-frequency comparison. The modification of inversion frequency of the MOR and the emergence of the additional reversal frequency (in the high-frequency regime) characterize the chiral reversal of rotatory power in rotating plasmas.

 We have also examined absorption aspects for the cases of nonrotating chiral plasma, rotating non-chiral plasma, and rotating chiral plasma, as illustrated in Figs.~\ref{PLOT-DC-1} and \ref{PLOT-DC-2}. One notices that the presence of the chiral factor modifies the frequency regions where dichroism occurs when compared to the purely rotating and nonrotating chiral plasma cases. In particular, the chiral contribution can mitigate or suppress the dichroism observed in a purely rotating plasma at low frequencies, as shown in Figs.~\ref{PLOT-DC-1} and \ref{PLOT-DC-2}. This behavior, together with the RP reversals discussed previously, provides optical signatures that may be useful for identifying the presence of chiral currents in rotating magnetized plasmas.

It is also worth emphasizing that the optical {aspects} examined here  provide theoretical insights into how {chiral magnetic currents modify} the birefringence and absorption properties of rotating magnetized plasmas, with potential relevance to astrophysical environments, particularly pulsar magnetospheres, where rotation and anomalous chiral processes are supposed to coexist~\cite{Gorbar2022}. Although the present {analysis is based on} an idealized cold plasma model, the  RP reversals and modifications of dichroic regions {obtained here} suggest possible {routes to investigate} the interplay between mechanical rotation and chiral effects.

Finally, we summarize some of the main aspects studied in this work in Tab.~\ref{tab:comparison-rotating-chiral}  for the three scenarios examined: (i) rotating non-chiral plasma; (ii) non-rotating chiral plasma; and (iii) rotating chiral plasma.

\begin{acknowledgments}
	
The authors express their gratitude to FAPEMA, CNPq, and CAPES (Brazilian research agencies) for their invaluable financial support.  M.M.F. is supported by CNPq/Produtividade 317048/2023-6, and CNPq/Universal/420896/2025-2. P.D.S.S. is grateful to Produtividade/FAPEMA/CNPq/12649/25, and UFMA. J.P.S.M.~is supported by CNPq through the postdoctoral fellowship PCI-DB 326326/2026-0. Furthermore, we are indebted to CAPES/Finance Code 001 and FAPEMA/INFRA-15806/25.

\end{acknowledgments}

 \appendix

\section{The wave equation general form} \label{AppA}

We consider constitutive relations of the form given by Eqs.~(\ref{rc1}) and~(\ref{rc2}) and describe the response of the medium through a general susceptibility tensor $\bar{\chi}_{ij}(\omega')$. We assume that 
$\bar{\chi}_{31}(\omega')
=
\bar{ \chi}_{13}(\omega')
=
\bar{ \chi}_{32}(\omega')
=
\bar{ \chi}_{23}(\omega')
=0$.
We assume a homogeneous medium, so the remaining components are independent of position. To keep the discussion general, we leave their frequency dependence unspecified. These components may, for example, take the forms given by Eqs.~(\ref{suscep1}) and~(\ref{suscep2}). The corresponding permittivity tensor is then written as
$\epsilon_{ij} = \delta_{ij} + \bar{ \chi}_{ij}(\omega')$ with the field dynamics given by the set of Eqs.~(\ref{meq1})~and~(\ref{meq2}).

To derive the wave equation for the magnetic field $\bm B$ in this general setting, we first take the curl of the constitutive relation \eqref{rc1}. This allows us to express $\bm \nabla \times \bm H$ in terms of the fields $\bm B$ and $\bm E$, the velocity of the medium $\bm v$, and the components of the susceptibility tensor. Similarly, solving \eqref{rc1} for $\bm H$ and substituting the result into \eqref{rc2} gives $\bm D$ in terms of the same quantities. Substituting these expressions into the Ampère--Maxwell equation then allows us to write it entirely in terms of these quantities. This is, retaining terms only up to first order in $\bm v/c$,
\begin{align} \label{APres1}
    c ( \bm \nabla  \times \bm B)_i =&\;    \dfrac{1}{c} \partial_t \Big[ \Big( \delta_{ij} + \bar{ \chi}_{ij} (\omega') \Big)  E_j \Big] \nonumber \\
    &\; + \partial_t  \bigg[  \bar{ \chi}_{ij} (\omega') \Big( \varepsilon_{jkl} \,   \beta_k  \,   B_l  \Big) \bigg] \nonumber \\
    &\; -   \varepsilon_{ijk}  \nabla_j \bigg[ \varepsilon_{klm} \,  \beta_l \,  \bar{ \chi}_{mn} (\omega')   E_n \bigg] 
\end{align}
with  $\beta_i = v_i /c$.

Omitting the component indices in the last term of \eqref{APres1}, we can rewrite it as a linear operator acting on $\bar{\bm \chi}(\omega') \cdot \bm E$. Specifically,
\begin{align} \label{APres2}
    \bm \nabla \times \bigl[\bm \beta \times
    \bigl(\bar{\bm \chi}(\omega') \cdot \bm E\bigr)\bigr]
    =
    \bm Q \bigl[\bar{\bm \chi}(\omega') \cdot \bm E\bigr].
\end{align}
To construct the operator $\bm Q$, we first express the velocity of the medium in terms of its angular velocity $\bm \Omega$ and the position vector $\bm r$ in the observer's frame:
\begin{align}
    \bm \beta = \frac{\bm \Omega \times \bm r}{c}.
\end{align}
Throughout, we retain terms only up to first order in $\bm v/c$ and assume uniform rotation about the $\hat{\bm z}$ axis, with $\bm \Omega = \Omega \hat{\bm z}$. The velocity field is therefore
\begin{align} \label{vecv}
    \bm v = \Omega
    \begin{pmatrix}
        -y \\
        x \\
        0
    \end{pmatrix}.
\end{align}
We also assume that the electromagnetic wave propagates along the rotation axis, so that $\bm k = k \hat{\bm z}$.
To evaluate the left-hand side of \eqref{APres2}, we define $\bm F \equiv \bar{\bm \chi}(\omega') \cdot \bm E$ and use the vector identity
\begin{align} \label{Apres3}
    \bm \nabla \times (\bm \beta \times \bm F)
    ={}& \bm \beta (\bm \nabla \cdot \bm F)
    - \bm F (\bm \nabla \cdot \bm \beta)
    \nonumber \\
    &+ (\bm F \cdot \bm \nabla)\bm \beta
    - (\bm \beta \cdot \bm \nabla)\bm F.
\end{align}

From the definitions above, we immediately find that $\bm \nabla \cdot \bm \beta = 0$, so the second term on the right-hand side of \eqref{Apres3} vanishes. The third term can be written in the compact form
\begin{align}
  (\bm F \cdot \bm  \nabla) \bm \beta      = \dfrac{\Omega}{c}
    \begin{pmatrix}
    - F_y \\
      F_x\\
      0
    \end{pmatrix}  = \dfrac{\Omega}{c} \hat{\bm z} \times \bm F .
\end{align}
Following Ref.~\cite{Gueroult19}, we consider a plane wave propagating along the rotation axis. At zeroth order in $\bm\beta$, the fields depend only on $z$ and $t$. Rotation introduces corrections of order $\beta$, which may also depend on $x$ and $y$. In terms already proportional to $\bm\beta$, derivatives of these corrections contribute only at order $\beta^2$ and can therefore be neglected. Thus, when differentiating the fields in these terms, we can use $\bm\nabla \to \hat{\bm z}\,\partial_z$. The spatial derivatives of $\bm\beta$ must still be kept, since the velocity field depends explicitly on $x$ and $y$. Under this approximation, the fourth term on the right-hand side of \eqref{Apres3} vanishes to first order in $\bm\beta$, since it involves only transverse derivatives of $\bm F$:
\begin{align}
    -(\bm \beta \cdot \bm \nabla)\bm F
    &= \frac{\Omega}{c}
    \begin{pmatrix}
        y \partial_x F_x - x \partial_y F_x \\
        y \partial_x F_y - x \partial_y F_y \\
        y \partial_x F_z - x \partial_y F_z
    \end{pmatrix}
    = 0.
\end{align}
Finally, using the same approximation for the field derivatives, the first term can be written as
\begin{align}
    \bm \beta (\bm \nabla \cdot \bm F)
    ={}& \frac{\Omega}{c}
    \begin{pmatrix}
        -y \\
        x \\
        0
    \end{pmatrix}
    \begin{pmatrix}
        \partial_x & \partial_y & \partial_z
    \end{pmatrix}
    \begin{pmatrix}
        F_x \\
        F_y \\
        F_z
    \end{pmatrix}
    \nonumber \\
    ={}& \frac{\Omega}{c}
    \left[
    \begin{pmatrix}
        0 & 0 & -y \\
        0 & 0 & x \\
        y & -x & 0
    \end{pmatrix}
    \partial_z \bm F
    \right.
    \nonumber \\
    &\left.
    + \begin{pmatrix}
        0 \\
        0 \\
        x \partial_z F_y - y \partial_z F_x
    \end{pmatrix}
    \right].
\end{align}
Defining
\begin{align}
    Q_1 &\equiv
    \begin{pmatrix}
        0 & 0 & x \\
        0 & 0 & y \\
        -x & -y & 0
    \end{pmatrix}
    \quad \text{and}
    \quad
    Q_2 \equiv
    \begin{pmatrix}
        0 & 0 & -y \\
        0 & 0 & x \\
        y & -x & 0
    \end{pmatrix}
    \partial_z,
\end{align}
we can express the first term in the compact form
\begin{align}
    \bm \beta (\bm \nabla \cdot \bm F)
    = \frac{\Omega}{c}
    \Big[
        Q_1 \cdot \bm \nabla \times
        + Q_2 \cdot
    \Big]\bm F,
\end{align}
where $\bm\nabla$ is replaced by $\hat{\bm z}\,\partial_z$ when acting on $\bm F$. Combining these results, \eqref{Apres3} becomes
\begin{align}
    \bm \nabla \times (\bm \beta \times \bm F)
    = \frac{\Omega}{c}
    \Big[
        Q_1 \cdot \bm \nabla \times
        + Q_2 \cdot
        + \hat{\bm z} \times
    \Big]\bm F.
\end{align}
Therefore, the operator $\bm Q$ introduced in \eqref{APres2} is given by
\begin{align}
    \bm Q
    = \frac{\Omega}{c}
    \Big[
        Q_1 \cdot \bm \nabla \times
        + Q_2 \cdot
        + \hat{\bm z} \times
    \Big],
\end{align}
in agreement with Ref.~\cite{Gueroult19}. The   action of $Q_2\cdot$ and $\hat{\bm z}\times$ on $\bar{\bm \chi}(\omega') \cdot \bm E$ produces terms proportional to $\partial_z E_z$ and since $E_z$ is of first order in $\beta$, these terms would contribute only at second order after including the overall factor $\Omega/c$, and could therefore be neglected \cite{Gueroult19}. We are then left with a term of the form    $
(\Omega / c ) \, Q_1 \cdot \bm\nabla \times
    \bigl(\bar{\bm\chi}(\omega') \cdot \bm E\bigr)$.
To simplify this term, we use the following identity, valid for a
differentiable vector field $\bm f:\mathbb{R}^3\to\mathbb{R}^3$
and a constant $3\times3$ matrix $M$:
\begin{align} \label{cond1}
    \bm\nabla \times (M\bm f)
    =
    N \cdot (\bm\nabla \times \bm f)
    -
    (M \cdot \bm\nabla) \times \bm f,
\end{align}
where
\begin{align}
    N = \operatorname{tr}(M)\,I - M^T, 
\end{align}
with $I$ being the identity matrix. 
We apply this identity to
$\bm\nabla \times \bigl(\bar{\bm\chi}(\omega') \cdot \bm E\bigr)$
by setting $\bm f \equiv \bm E$ and
$M \equiv \bar{\bm\chi}(\omega')$.
The corresponding matrix $N$ is therefore
\begin{align} \label{cond3}
    N =
    \begin{pmatrix}
        \bar\chi_\perp + \bar\chi_\parallel
        & -i\bar\chi_x & 0 \\
        i\bar\chi_x
        & \bar\chi_\perp + \bar\chi_\parallel & 0 \\
        0 & 0 & 2\bar\chi_\perp
    \end{pmatrix}.
\end{align}
Using $\bm\nabla \to \hat{\bm z}\,\partial_z$ for the field
derivatives in this term, we obtain
\begin{align}
    \bigl[
        (\bar{\bm\chi}(\omega')\cdot\bm\nabla)\times\bm E
    \bigr]_i
    &=
    \varepsilon_{i3k}\,
    \bar\chi_{33}(\omega')\,\partial_z E_k
    \nonumber\\
    &=
    \bar\chi_\parallel\,(\bm\nabla\times\bm E)_i.
    \label{cond4}
\end{align}
Finally, substituting \eqref{cond3} and \eqref{cond4} into
the identity \eqref{cond1}, we can write \eqref{APres2} as
\begin{align} \label{APres4}
    \bm\nabla\times
    \bigl[
        \bm\beta\times
        \bigl(\bar{\bm\chi}(\omega')\cdot\bm E\bigr)
    \bigr]
    &=
    \frac{\Omega}{c}\,
    Q_1\cdot\bar{\bm\chi}^{\dagger}
    \cdot(\bm\nabla\times\bm E) \nonumber \\
    &= - \frac{\Omega}{c}\,
    Q_1\cdot\bar{\bm\chi}^{\dagger}
    \cdot(\partial_t \bm B) ,
\end{align}
where
\begin{align}
    \bar{\bm\chi}^{\dagger}
    =
    \begin{pmatrix}
        \bar\chi_\perp & -i\bar\chi_x & 0\\
        i\bar\chi_x & \bar\chi_\perp & 0\\
        0 & 0 & 2\bar\chi_\perp-\bar\chi_\parallel
    \end{pmatrix},
\end{align}
again in agreement with Ref.~\cite{Gueroult19}.

With result (\ref{APres4}) in hand, we find that all terms in the Ampère--Maxwell equation (\ref{APres1}) depend on operators acting on the magnetic field, except for the first term on the right-hand side of the equality, which has derivatives acting on the electric field. This term can be written in the desired form, with derivatives acting on the magnetic field, when we take the curl of \eqref{APres1}. The curl of this first term  can also be simplified in light of Eq.~\eqref{cond1} and Faraday--Lenz law. In this sense, the modified wave equation for the magnetic field takes the form
\begin{align} \label{amp5}
       & \bm I \cdot \bm \nabla^2\bm B  -\dfrac{1}{c^2}  \Big( \bm I+  \bar{\bm  \chi}^\dagger \big) \cdot \partial_t^2\bm B    + \dfrac{\Omega}{c^2}  \bm \nabla  \times \Big( Q_1 \bar{\bm \chi}^\dagger \cdot  \partial_t \bm B \Big)   \nonumber \\
        & +\dfrac{1}{c} \partial_t  \bm \nabla  \times\Big[\bar{\bm \chi}(\omega') \cdot (\bm \beta \times \bm B) \Big] = 0 .
\end{align}

We now assume a solution of the form
\begin{align}
    \bm B = \bm B_0 e^{i(kx-\omega t)}
    = \begin{pmatrix}
        B_x \\ B_y \\ 0
    \end{pmatrix} e^{i(kx-\omega t)}.
\end{align}
The wave equation can then be written as a $2\times2$ matrix equation for the two-dimensional vector $\bm b = \bm b_0 e^{i(kz-\omega t)} = (B_x\hat{\bm x}+B_y\hat{\bm y})e^{i(kz-\omega t)}$. The first two terms of \eqref{amp5} can be written directly in matrix form in terms of $\bm b$. For the last term, we also neglect terms containing time derivatives of $\bm\beta$, since they give contributions of higher order in $\bm\beta$. We therefore obtain
\begin{align} \label{matrix2}
    \partial_t\bm\nabla \! \times \!
    \Big[\bar{\bm\chi}(\omega') \! \cdot \!
    (\bm\beta\times\bm B)\Big]
    ={}& i\frac{\omega\Omega}{c}\bar\chi_\parallel
    \Big[\partial_y(yB_y+xB_x)
    \nonumber\\
    &-\partial_x(yB_y+xB_x)\Big]
    e^{i(kz-\omega t)}
    \nonumber\\
    ={}& i\frac{\omega\Omega}{c^2}\bar\chi_\parallel
    \begin{pmatrix}
        0 & 1\\
        -1 & 0
    \end{pmatrix}\bm b.
\end{align}
In the first equality, we have written out the indices and collected the nonzero components. Finally, following a procedure similar to that used for the
previous term, we find that the nontrivial components of the
third term in \eqref{amp5} take the form

\begin{align}
    \bm\nabla\times
    \Big(Q_1\bar{\bm\chi}^{\dagger}\cdot\partial_t\bm B\Big)
    ={}& -i\omega\,(\nabla_1+\nabla_2)
    (Q_1)_{3l}\bar\chi^{\dagger}_{lm}B_m
    \nonumber\\
    ={}& \omega
    \begin{pmatrix}
        -\bar\chi_\times & i\bar\chi_\perp\\
        -i\bar\chi_\perp & -\bar\chi_\times
    \end{pmatrix}\bm b.
\end{align}
Combining all terms and defining $n^2 = c^2k^2/\omega^2$ and the quantities
\begin{align}
    \chi_\perp &=  \bar\chi_\perp   - \dfrac{\Omega}{\omega}  \bar \chi_\times , \\
    \chi_\times &=  \bar \chi_\times  - \dfrac{\Omega}{\omega} (\bar\chi_\parallel + \bar\chi_\perp ) , 
\end{align}
the wave equation assumes the form
\begin{align}
    \begin{pmatrix}
    1 + \chi_\perp   -n^2  &  - i \chi_\times\\
     i \chi_\times &  1 + \chi_\perp   -n^2  
\end{pmatrix}    \begin{pmatrix}
    B_x \\
    B_y
\end{pmatrix}  = 0.
\end{align}

We emphasize that this derivation is general enough to validate both the wave equation \eqref{waveEq1}, presented in Ref.~\cite{Gueroult19}, and the wave equation \eqref{waveEq1B}, proposed in this work. The only restriction on the susceptibility components is that they do not depend on position, as required for a homogeneous medium. Their frequency dependence is otherwise arbitrary.


\begin{thebibliography}{99}

\bibitem{refJACKSON} J.D. Jackson, \textit{Classical Electrodynamics}, 3rd ed. (John Wiley \& Sons, New York, 1999).
        
\bibitem{refZANGWILL} A.~Zangwill, \textit{Modern Electrodynamics} (Cambridge University Press, New York, 2012).	

\bibitem{Stix} T.H. Stix, \textit{Waves in Plasmas} (Springer, New York, 1992).

\bibitem{STURROK}P.A. Sturrock, \textit{Plasma Physics: An Introduction to the Theory of Astrophysical, Geophysical and Laboratory Plasmas}, (Cambridge University Press, Cambridge, England, 1994).

\bibitem{Boyd} T.J.M. Boyd and J.J. Sanderson, \textit{The Physics of plasmas}
(Cambridge University Press, New York, 2003).

\bibitem{Bittencourt} J.A. Bittencourt, \textit{Fundamentals of Plasma Physics}, 3rd ed. (Springer, New York, 2004).
		
\bibitem{Gurnett} D.A. Gurnett and A. Bhattacharjee, {\it Introduction to Plasma Physics} (Cambridge University Press, Cambridge, 2005).

\bibitem{Piel} A. Piel, \textit{Plasmas Physics - An Introduction to Laboratory, Space, and Fusion Plasmas} (Springer, Heidelberg, 2010).

\bibitem{Chabert11} P. Chabert and N. Braithwaite, \textit{Physics of Radio-Frequency Plasmas} (Cambridge University Press, Cambridge, 2011).

\bibitem{refHartree}
D.R. Hartree,
The propagation of electromagnetic waves in a stratified medium, \href{ https://doi.org/10.1017/S0305004100018600}{Mathematical Proc. Cambridge Philos. Soc. \textbf{25}, 97 (1929)}.

\bibitem{Porter} W.S. Porter and E.M. Bock Jr., Faraday effect in a plasma, \href{https://doi.org/10.1119/1.1971154}{Am. J. Phys. \textbf{33}, 1070 (1965)}.

\bibitem{Appleton32} 
E.V. Appleton and  G. Builder, The ionosphere as a doubly refracting medium. \href{https://doi.org/10.1088/0959-5309/45/2/307}{Proc. Phys. Soc. \textbf{45} 208, (1932)}; E. V. Appleton, Wireless studies of the ionosphere, \href{https://doi.org/10.1049/pws.1932.0027}{J. Inst. Electr. Eng. \textbf{7}, 257 (1932)}.

\bibitem{RATCLIFF2}	 J. A. Ratcliff,
The formation of the ionosphere. Ideas of the early years (1925-1955). \href{https://doi.org/10.1016/0021-9169(74)90147-0}{J. Atmos. Terr. Phys. \textbf{36}, 2167 (1974)}.


\bibitem{Helayel}F. Haas,  P. Gaete,  L. P. R. Ospedal, and José Abdalla Helayël-Neto, Modified plasma waves described by a logarithmic electrodynamics, \href{https://doi.org/10.1063/1.5094769}{Phys. Plasmas \textbf{26}, 042108 (2019)}.

\bibitem{Terças18} H. Terças, J.D. Rodrigues, and J.T. Mendonça, Axion-Plasmon Polaritons in Strongly Magnetized Plasmas, \href{https://doi.org/10.1103/PhysRevLett.120.181803}{Phys. Rev. Lett. \textbf{120}, 181803 (2018)}.
%
\bibitem{Chang1} M.-C. Chang and M.-F. Yang, Optical signature of topological insulators, \href{https:10.1103/PhysRevB.80.113304}{Phys. Rev. B \textbf{80}, 113304 (2009)}.
	
\bibitem{Qiu} Z.~Qiu, G.~Cao and X.-G.~Huang, Electrodynamics of chiral matter,
\href{https://doi.org/10.1103/PhysRevD.95.036002}{Phys. Rev. D \textbf{95}, 036002 (2017)}.
%

\bibitem{Zou}
Z.-W. Zuo, D.-B. Ling, L. Shend, and D.Y. Xing, Optical properties for topological insulators with metamaterials, \href{http://dx.doi.org/10.1016/j.physleta.2013.09.004}{Phys. Lett. A {\bf{377}}, 2909-2015 (2013)}.


\bibitem{Fermi23} E. Fermi, Sul trascinamento del piano di polarizzazione da parte di un messo rotante,\href{https://operedigitali.lincei.it/rendicontiFMN/rol/visabs.php?lang=it&type=mat&fileId=6359}{Bend. Lincei \textbf{32}, 115 (1923)}.
%
\bibitem{Leonhardt1} U. Leonhardt and P. Piwnicki, Optics of nonuniformly moving media, \href{https://doi.org/10.1103/PhysRevA.60.4301}{Phys. Rev. A \textbf{60}, 4301 (1999)}.
%
\bibitem{Leonhardt2} U. Leonhardt and P. Piwnicki, Relativistic Effects of Light in Moving Media with Extremely Low Group Velocity, \href{https://doi.org/10.1103/PhysRevLett.84.822}{Phys. Rev. Lett. \textbf{84}, 822 (2000)}.
%
\bibitem{Kong1} T.M. Grzegorczyk and J.A. Kong, Electrodynamics of moving media inducing positive and negative refraction, \href{https://doi.org/10.1103/PhysRevB.74.033102}{Phys. Rev. B \textbf{74}, 033102 (2006)}.
%
\bibitem{Mackay} T.G. Mackay and A. Lakhtakia, Negative phase velocity in a uniformly moving, homogeneous, isotropic, dielectric-magnetic medium, \href{https://doi.org/10.1088/0305-4470/37/21/015}{J. Phys. A: Math. Gen. 37, 5697 (2004)}.
%
\bibitem{Fumeron}S. Fumeron, P. Vaveliuk, E. Faudot, and F. Moraes, Kinematic negative birefringence in fast-moving dielectrics \href{https://opg.optica.org/josab/abstract.cfm?URI=josab-28-4-765}{J. Opt. Soc. Am. B \textbf{28}, 765 (2011)}.

%
\bibitem{Player76} M.A. Player, On the dragging of the plane of polarization of light propagating in a rotating medium, \href{https://royalsocietypublishing.org/rspa/article/349/1659/441/14265/On-the-dragging-of-the-plane-of-polarization-of}{Proc. R. Soc. Lond. A. \textbf{349}, 441 (1976)}.
%
 \bibitem{Carusotto}I. Carusotto, M. Artoni, G.C. La Rocca, and F. Bassani, Transverse Fresnel-Fizeau drag effects in strongly dispersive media, \href{https://doi.org/10.1103/PhysRevA.68.063819}{Phys. Rev. A \textbf{68}, 063819 (2003)}.
%
\bibitem{Padgett} M. Padgett, G. Whyte, J. Girkin, A. Wright, L. Allen, P. Öhberg, and S.M. Barnett, Polarization and image rotation
induced by a rotating dielectric rod: An optical angular
momentum interpretation, \href{https://doi.org/10.1364/OL.31.002205}{Opt. Lett. \textbf{31}, 2205 (2006)}.


\bibitem{Gotte07} J.B. Götte, S.M. Barnett,  and M. Padgett, On the dragging of light by a rotating medium,  \href{https://royalsocietypublishing.org/rspa/article/463/2085/2185/82167/On-the-dragging-of-light-by-a-rotating-medium}{Proc. R. Soc. A \textbf{463}, 2185 (2007)}.


\bibitem{Gueroult23} R. Gueroult, J.-M. Rax, and N.J. Fisch,  \textit{Wave propagation in rotating magnetised plasmas}, \href{https://iopscience.iop.org/article/10.1088/1361-6587/acb1d4}{Plasma Phys. Control. Fusion \textbf{65}, 034006 (2023)}.



\bibitem{Langlois25} J. Langlois, A. Braud, and R. Gueroult, Fresnel drag in a moving magnetised plasma, \href{https://www.cambridge.org/core/journals/journal-of-plasma-physics/article/fresnel-drag-in-a-moving-magnetised-plasma/6385DD9B16B3168FF483FEF61FC83B54}{J. Plasma Phys. \textbf{91}, E47 (2025)}

\bibitem{Gueroult25} R. Gueroult, S. Tripathi, J. Han, P. Pribyl, J.-M. Rax, and N.J. Fisch, Image Rotation in Plasmas, \href{https://journals.aps.org/prl/abstract/10.1103/swrn-w3yf}{Phys. Rev. Lett. \textbf{134}, 245101 (2025)}.

\bibitem{Gueroult} R. Gueroult, J.-M. Rax, and N.J. Fisch, Enhanced tuneable rotatory power in a rotating plasma, \href{https://doi.org/10.1103/PhysRevE.102.051202}{Phys. Rev. E \textbf{102}, 051202(R) (2020)}.

\bibitem{Gueroult19} R. Gueroult, Y. Shi, J.-M. Rax, and N. J. Fisch, \textit{Determining the rotation direction in pulsars},  \href{https://www.nature.com/articles/s41467-019-11243-4}{Nat. Commun. \textbf{10}, 3232 (2019)}. 

\bibitem{Fukushima} K.~Fukushima, D.E.~Kharzeev, and H.J.~Warringa, Chiral magnetic effect,
\href{https://doi.org/10.1103/PhysRevD.78.074033}{Phys. Rev. D \textbf{78}, 074033 (2008)}; D.E.~Kharzeev and H. J.~Warringa, Chiral magnetic conductivity, \href{https://doi.org/10.1103/PhysRevD.80.034028}{Phys. Rev. D \textbf{80}, 034028 (2009)}.

\bibitem{Kharzeev1} D.E.~Kharzeev, The chiral magnetic effect and anomaly-induced transport, \href{https://doi.org/10.1016/j.ppnp.2014.01.002}{Prog. Part. Nucl. Phys. {\bf 75}, 133 (2014)};



\bibitem{Fukushima08} K. Fukushima, D.E. Kharzeev, and H. J. Warringa, Chiral magnetic effect, \href{https://doi.org/10.1103/PhysRevD.78.074033}{Phys. Rev. D \textbf{78}, 074033 (2008)}.

 \bibitem{Inghirami20} G. Inghirami, M. Mace, Y. Hirono, L. Del Zanna, D.E. Kharzeev, and M. Bleicher, Magnetic fields in heavy ion collisions: flow and charge transport, \href{https://link.springer.com/article/10.1140/epjc/s10052-020-7847-4}{Eur. Phys. J. C \textbf{80}, 293 (2020)}.

\bibitem{Dvornikov15} M. Dvornikov and V.B. Semikoz, Magnetic field instability in a neutron star driven by the electroweak electron-nucleon interaction versus the chiral magnetic effect, \href{https://doi.org/10.1103/PhysRevD.91.061301}{Phys. Rev. D \textbf{91}, 061301(R) (2015)}.

\bibitem{Dvornikov17} M. Dvornikov and V.B. Semikoz, Influence of the turbulent motion on the chiral magnetic effect in the early universe, \href{https://doi.org/10.1103/PhysRevD.95.043538}{Phys. Rev. D \textbf{95}, 043538 (2017}).

\bibitem{Leite} G.~Sigl and N.~Leite, Chiral magnetic effect in protoneutron stars and magnetic field spectral evolution, \href{https://ui.adsabs.harvard.edu/link_gateway/2016JCAP...01..025S/doi:10.1088/1475-7516/2016/01/025}{J. Cosmol. Astropart. Phys. \textbf{01} (2016) 025}.

\bibitem{LiKharzeev} Q.~Li, D.E.~Kharzeev, C.~Zhang, Y.~Huang, I.~Pletikosi\'{c}, A.V.~Fedorov, R.D.~Zhong, J.A.~Schneeloch, G.D~Gu, and T.~Valla,
Chiral magnetic effect in $\mathrm{ZrTe_5}$,
\href{https://doi.org/10.1038/nphys3648}{Nat. Phys. \textbf{12}, 550 (2016)}.


\bibitem{Maxim1} M.~Dvornikov and V.B.~Semikoz, Instability of magnetic fields in electroweak plasma driven by neutrino asymmetries,
\href{http://dx.doi.org/10.1088/1475-7516/2014/05/002}{J. Cosmol. Astropart. Phys. \textbf{05}, 002 (2014)}.

\bibitem{Dvornikov} M.~Dvornikov and V.B.~Semikoz, Magnetic field instability in a neutron star driven by the electroweak electron-nucleon interaction versus the chiral magnetic effect, 
\href{https://doi.org/10.1103/PhysRevD.91.061301}{Phys. Rev. D \textbf{91}, 061301(R) (2015)}.

\bibitem{Dvornikov18a} M. Dvornikov, Chiral magnetic effect in the presence of an external axial-vector field, \href{https://doi.org/10.1103/PhysRevD.98.036016}{Phys. Rev. D \textbf{98}, 036016 (2018)}. 

\bibitem{Dvornikov18b} M.~Dvornikov, Electric current induced by an external magnetic field in the presence of electroweak matter,
\href{https://doi.org/10.1051/epjconf/201819105008}{EPJ Web Conf. \textbf{191}, 05008 (2018)}.

\bibitem{Landsteiner} K.~Landsteiner, Anomalous transport of Weyl fermions in Weyl semimetals, \href{https://doi.org/10.1103/PhysRevB.89.075124}{Phys. Rev. B \textbf{89}, 075124 (2014)}.

\bibitem{Kharzeev17} D.E. Kharzeev, Chiral magnetic superconductivity, \href{https://doi.org/10.1051/epjconf/201713701011}{EPJ Web Conf. \textbf{137}, 01011 (2017)}.

\bibitem{Wilczek} F. Wilczek, Two Applications of Axion Electrodynamics, \href{https://doi.org/10.1103/PhysRevLett.58.1799}{Phys. Rev. Lett. \textbf{58}, 1799 (1987)}.

\bibitem{Sikivie} P. Sikivie, Invisible axion search methods, \href{https://doi.org/10.1103/RevModPhys.93.015004}{Rev. Mod. Phys. \textbf{93}, 015004 (2021)}.

\bibitem{Sekine} A. Sekine and K. Nomura, Axion electrodynamics in
topological materials, \href{https://doi.org/10.1063/5.0038804}{J. Appl.Phys. \textbf{129}, 141101 (2021)}.

\bibitem{Paixao}J.M.A. Paix\~ao, L.P.R. Ospedal, M.J. Neves, and J.A. Helay\"el-Neto, The axion-photon mixing in non-linear electrodynamic scenarios, \href{https://doi.org/10.1007/JHEP10(2022)160}{J. High Energy Phys. 10 (2022) 160}.

\bibitem{Barnes} E. Barnes, J.J. Heremans, and Djordje Minic, Electromagnetic Signatures of the Chiral Anomaly in Weyl Semimetals, \href{10.1103/PhysRevLett.117.217204}{Phys. Rev. Lett. \textbf{117}, 217204 (2016)}.


\bibitem{KDeng} K. Deng, J. S. Van Dyke, D. Minic, J. J. Heremans, and E. Barnes, Exploring self-consistency of the equations of axion electrodynamics in Weyl semimetals, \href{https://doi.org/10.1103/PhysRevB.104.075202}{Phys. Rev. B \textbf{104}, 075202 (2021)}.


\bibitem{Pedro1} P.D.S.~Silva, M.M.~Ferreira Jr., M.~Schreck, and L.F.~Urrutia, Magnetic-conductivity effects on electromagnetic propagation in
dispersive matter, \href{https://journals.aps.org/prd/abstract/10.1103/PhysRevD.102.076001}{Phys. Rev. D {\bf{102}}, 076001 (2020)}.

\bibitem{PedroPRB2024A} P.D.S. Silva, M.J. Neves, M.M. Ferreira Jr.,  Optical properties and energy propagation in a dielectric medium supporting magnetic current, \href{https://doi.org/10.1103/PhysRevB.109.184439}{Phys. Rev. B {\bf{109}}, 184439 (2024)}.


\bibitem{PRB-Pedro-Ronald}
P.D.S. Silva, R. A. Pereira, and M.M. Ferreira Jr., Optical reflection signature of an axion dielectric with magnetic current, \href{https://doi.org/10.1103/PhysRevB.110.174427}{Phys. Rev. B \textbf{110}, 174427 (2024)}.

\bibitem{CFJ} S.M.~Carroll, G.B.~Field, and R.~Jackiw, Limits on a Lorentz- and parity-violating modification of electrodynamics,
\href{https://doi.org/10.1103/PhysRevD.41.1231}{Phys. Rev. D \textbf{41}, 1231 (1990)}.

\bibitem{Colladay} D.~Colladay and V.A.~Kosteleck\'{y}, \textit{CPT} violation and the standard model,
\href{https://doi.org/10.1103/PhysRevD.55.6760}{Phys. Rev. D \textbf{55}, 6760 (1997)};
Lorentz-violating extension of the standard model,
\href{https://doi.org/10.1103/PhysRevD.58.116002}{Phys. Rev. D \textbf{58}, 116002 (1998)}.

\bibitem{CFJ2}A.A.~Andrianov and R.~Soldati, Lorentz symmetry breaking in Abelian vector-field models with Wess-Zumino interaction,
\href{https://doi.org/10.1103/PhysRevD.51.5961}{Phys. Rev. D \textbf{51}, 5961 (1995)};
Patterns of Lorentz symmetry breaking in QED by \textit{CPT}-odd interaction,
\href{https://doi.org/10.1016/S0370-2693(98)00823-5}{Phys. Lett. B \textbf{435}, 449 (1998)};
A.A.~Andrianov, R.~Soldati, and L.~Sorbo, Dynamical Lorentz symmetry breaking from a (3+1)-dimensional axion-Wess-Zumino model,
\href{https://doi.org/10.1103/PhysRevD.59.025002}{Phys. Rev. D \textbf{59}, 025002 (1999)}.
\bibitem{CFJ3}
J.~Alfaro, A.A.~Andrianov, M.~Cambiaso, P.~Giacconi, and R.~Soldati, Bare and induced Lorentz and \textit{CPT} invariance violations in QED,
\href{https://doi.org/10.1142/S0217751X10049293}{Int. J. Mod. Phys. A \textbf{25}, 3271 (2010)}; A.A.~Andrianov, D.~Espriu, P.~Giacconi, and R.~Soldati, Anomalous positron excess from Lorentz-violating QED,
\href{https://doi.org/10.1088/1126-6708/2009/09/057}{J. High Energy Phys. \textbf{09} (2009) 057}.

\bibitem{CFJ4} L.C.T. Brito, J.C.C. Felipe, A.Yu. Petrov, and A.P. Baeta Scarpelli, No radiative corrections to the Carroll-Field-Jackiw term beyond one-loop order, \href{https://doi.org/10.1142/S0217751X21500330} {Int. J. Mod. Phys. A \textbf{36}, 2150033 (2021)}; J.F. Assun\c{c}\~ao, T. Mariz, and A.Yu. Petrov, Nonanalyticity of the induced Carroll-Field-Jackiw term at finite temperature, \href{https://doi.org/10.1209/0295-5075/116/31003}{Europhys. Lett. \textbf{116}, 31003 (2016)}; 
J.C.C. Felipe, A.R. Vieira, A.L. Cherchiglia, A.P. Baêta Scarpelli, and M. Sampaio, Arbitrariness in the gravitational Chern-Simons-like term induced radiatively, \href{https://doi.org/10.1103/PhysRevD.89.105034} {Phys. Rev. D \textbf{89}, 105034 (2014)}; T.R.S. Santos and R.F. Sobreiro, Lorentz-violating Yang–Mills theory: Discussing the Chern–Simons-like term generation, \href{https://doi.org/10.1140/epjc/s10052-017-5472-7}{Eur. Phys. J. C \textbf{77}, 903 (2017)}.
\bibitem{CFJ5} R. Casana, M.M. Ferreira Jr., E. da Hora, and A.B.F. Neves, Maxwell-Chern-Simons vortices in a CPT-odd Lorentz-violating Higgs electrodynamics, \href{https://doi.org/10.1140/epjc/s10052-014-3064-3}{Eur. Phys. J. C \textbf{74}, 3064 (2014)}; R. Casana and L. Sourrouille, Self-dual Maxwell-Chern-Simons solitons from a Lorentz-violating model, \href{https://doi.org/10.1016/j.physletb.2013.08.051}{Phys. Lett. B \textbf{726}, 488 (2013)}.
	
\bibitem{CFJ6}H. Belich, L.D. Bernald, Patricio Gaete, and J.A. Helayël-Neto, The photino sector and a confining potential in a supersymetric Lorentz-symmetry-violating model, \href{https://doi.org/10.1140/epjc/s10052-013-2632-2}{Eur. Phys. J. C \textbf{73}, 2632 (2013)}; L. Bonetti, L.R. dos Santos Filho, J.A. Helayël-Neto, and A.D.A.M. Spallicci, Photon sector analysis of Super and Lorentz symmetry breaking: Effective photon mass, bi-refringence and dissipation, \href{https://doi.org/10.1140/epjc/s10052-018-6247-5}{Eur. Phys. J. C \textbf{78}, 811 (2018)}.

\bibitem{CFJ7}L.H.C. Borges and A.F. Ferrari, External sources in a minimal and nonminimal CPT-odd Lorentz violating Maxwell electrodynamics, \href{https://doi.org/10.1142/S0217732322500213}{Mod. Phys. Lett. A \textbf{37}, 2250021 (2022)}; Y.M.P. Gomes and P.C. Malta, Lab-based limits on the Carroll-Field-Jackiw Lorentz-violating electrodynamics, \href{https://doi.org/10.1103/PhysRevD.94.025031}{Phys. Rev. D \textbf{94}, 025031 (2016)}; M.M. Ferreira Jr, J.A. Helayël-Neto, C.M. Reyes, M. Schreck, and P.D.S. Silva, Unitarity in Stückelberg electrodynamics modified by a Carroll-Field-Jackiw term, \href{10.1016/j.physletb.2020.135379} {Phys. Lett. B \textbf{804}, 135379 (2020)};  A. Mart\'in-Ruiz and C. A. Escobar, Local effects of the quantum vacuum in Lorentz-violating electrodynamics, \href{https://doi.org/10.1103/PhysRevD.95.036011}{Phys. Rev. D \textbf{95}, 036011 (2017)}; G.F. de Carvalho, M. Fillion, P.C. Malta, C.A.D. Zarro, Limits on the Carroll-Field-Jackiw electrodynamics from geomagnetic data, \href{https://doi.org/10.1007/JHEP04(2026)163}{J. High Energy Phys. \textbf{04} (2026) 163}.

\bibitem{KM} V.A.~Kosteleck\'{y} and M.~Mewes, Cosmological Constraints on Lorentz Violation in Electrodynamics,
\href{https://doi.org/10.1103/PhysRevLett.87.251304}{Phys. Rev. Lett. \textbf{87}, 251304 (2001)};
Signals for Lorentz violation in electrodynamics,
\href{https://doi.org/10.1103/PhysRevD.66.056005}{Phys. Rev. D \textbf{66}, 056005 (2002)};
Sensitive Polarimetric Search for Relativity Violations in Gamma-Ray Bursts,
\href{https://doi.org/10.1103/PhysRevLett.97.140401}{Phys. Rev. Lett. \textbf{97}, 140401 (2006)}.

\bibitem{Schreck}F.R. Klinkhamer and M. Schreck, Consistency of isotropic modified Maxwell theory: Microcausality and unitarity, \href{https://doi.org/10.1016/j.nuclphysb.2011.02.011}{Nucl. Phys. B \textbf{848}, 90 (2011)}; M. Schreck, Analysis of the consistency of parity-odd nonbirefringent modified Maxwell theory, \href{10.1103/PhysRevD.86.065038}{Phys. Rev. D \textbf{86}, 065038 (2012)}.

\bibitem{CPTP} C.A.~Escobar and M.A.G.~Garcia, Full \textit{CPT}-even photon sector of the standard model extension at finite temperature,
\href{https://doi.org/10.1103/PhysRevD.92.025034}{Phys. Rev. D \textbf{92}, 025034 (2015)};
A.~Mart\'{i}n-Ruiz and C.A.~Escobar, Casimir effect between ponderable media as modeled by the standard model extension,
\href{https://doi.org/10.1103/PhysRevD.94.076010}{Phys. Rev. D \textbf{94}, 076010 (2016)}; L.H.C. Borges and A.F. Ferrari, Semi-transparent boundaries in CPT-even Lorentz violating electrodynamics, \href{https://doi.org/10.1016/j.nuclphysb.2022.115829}{Nucl. Phys. B \textbf{980}, 115829 (2022).}

\bibitem{Pedro2021} P.D.S. Silva, L. L. Santos, M.M. Ferreira, Jr., and M. Schreck, Effects of CPT-odd terms of dimensions three and five on electromagnetic propagation in continuous matter, \href{https://doi.org/10.1103/PhysRevD.104.116023}{Phy. Rev. D \textbf{104}, 116023 (2021)}.


\bibitem{Ribeiro23} F.S. Ribeiro, P.D.S. Silva, M.M. Ferreira Jr, Cold plasma modes in the chiral Maxwell-Carroll-Field-Jackiw electrodynamics, \href{https://doi.org/10.1103/PhysRevD.107.096018}{Phys. Rev. D \textbf{107}, 096018 (2023)}.

\bibitem{Ribeiro24} F.S. Ribeiro, P.D.S. Silva, M.M. Ferreira Jr, Anisotropic cold plasma modes in chiral vector Maxwell-Carroll-Field-Jackiw electrodynamics, \href{https://doi.org/10.1103/PhysRevD.109.076003}{Phys. Rev. D \textbf{109}, 076003 (2024)}

\bibitem{Ribeiro25a} F.S. Ribeiro, P.D.S. Silva, M.M. Ferreira Jr, Optical effects in unmagnetized cold plasmas by a chiral axion factor, \href{https://doi.org/10.1088/1361-6587/ad982c}{Plasma Phys. Control. Fusion \textbf{67}, 015013 (2025)}.

\bibitem{Ribeiro25b} F.S. Ribeiro, P.D.S. Silva, M.M. Ferreira Jr, Constraining CPT-odd electromagnetic chiral parameters with pulsar timing, \href{https://doi.org/10.1103/y8j5-tmpz}{Phys. Rev. D \textbf{112}, 036002 (2025)}; 
 F.S. Ribeiro, P.D.S. Silva, M.M. Ferreira Jr, Hypothesis of a bi-isotropic-like plasma permeating the interstellar space, \href{https://doi.org/10.1103/47sj-7m3c}{Phys. Rev. D \textbf{112}, 096014 (2025)}.

\bibitem{Ribeiro25c} F.S. Ribeiro, P.D.S. Silva, R. Casana, M.M. Ferreira Jr, Tight bounds on the Maxwell-Carroll-Field-Jackiw parameters using Fast Radio Bursts, \href{https://doi.org/10.1103/9gjb-c2n6}{Phys. Rev. D \textbf{114}, 056014 (2026)}.



\bibitem{Garetz} B.A. Garetz, Angular Doppler effect, \href{https://opg.optica.org/josa/abstract.cfm?URI=josa-71-5-609}{J. Opt. Soc. Am. \textbf{71}, 609 (1981)}.

\bibitem{Allen} J. Courtial, D. A. Robertson, K. Dholakia, L. Allen, and M.J. Padgett, Rotational Frequency Shift of a Light Beam, \href{https://doi.org/10.1103/PhysRevLett.81.4828}{Phys. Rev. Lett. \textbf{81}, 4828 (1998)}.

\bibitem{Emile} O. Emile, J. Emile, Rotational Doppler Effect: A Review, \href{https://doi.org/10.1002/andp.202300250}{Annalen der Physik \textbf{535}, 2300250 (2023).}

\bibitem{Pedro2022}
P. D. S. Silva and M. M. Ferreira, Jr., Rotatory power reversal induced by magnetic current in bi-isotropic media, Phys. Rev. B \textbf{106}, 144430 (2022).

\bibitem{Alex2025}
A. Q. Costa, P. D. S. Silva, and M. M. Ferreira, Jr., Double rotatory power reversal, continuous Kerr angle, and enhanced reflectance in bi-isotropic media with anomalous Hall current, Phys. Rev. B \textbf{112}, 085140 (2025).


\bibitem{Fowles} G. R. Fowles, \textit{Introduction to Modern Optics}, 2nd
ed. (Dover Publications, INC., New York, 1975); A. K. Bain, \textit{Crystal Optics: Properties and Applications} (Wiley-VCH Verlag GmbH \& Co. KGaA, Germany, 2019).

\bibitem{Gorbar2022}
E. V. Gorbar and I. A. Shovkovy,
Chiral anomalous processes in magnetospheres of pulsars and black holes,
\href{https://doi.org/10.1140/epjc/s10052-022-10604-6}
{Eur. Phys. J. C \textbf{82}, 625 (2022)}.


\end{thebibliography}
\end{document}